\documentclass[a4paper,fleqn]{cas-sc}

\usepackage[numbers]{natbib}
\usepackage{float}
\usepackage[normalem]{ulem} 
\usepackage{placeins}
\usepackage{orcidlink}

\usepackage{lineno}
\usepackage{tikz}

\usepackage{graphicx}
\usepackage{tikz}
\usepackage{xparse}
\usepackage{appendix}
\usepackage[normalem]{ulem}

\tikzset{
  overlaylabel/.style={
    anchor=north west,
    text=white,
    fill=black,
    fill opacity=0.4,
    text opacity=1,
    inner sep=2pt
  }
}

\NewDocumentCommand{\OverlayGraphic}{ O{} m m }{%
  \begin{tikzpicture}
    \node[anchor=south west, inner sep=0] (img) at (0,0)
      {\includegraphics[#1]{#2}};
    \begin{scope}[x={(img.south east)}, y={(img.north west)}]
      #3
    \end{scope}
  \end{tikzpicture}%
}

\NewDocumentCommand{\OverlayGraphicLabel}{ O{} m m O{0.02} O{0.98} O{} }{%
  \OverlayGraphic[#1]{#2}{%
    \node[overlaylabel,#6] at (#4,#5) {#3};
  }%
}

\def\tsc#1{\csdef{#1}{\textsc{\lowercase{#1}}\xspace}}
\tsc{WGM}
\tsc{QE}
\begin{document}
%\let\WriteBookmarks\relax
%\def\floatpagepagefraction{1}
%\def\textpagefraction{.001}
 
% SK: running heads were blank; added short title/authors (shown in blue)
\shorttitle{Transient poroelastic and electrical response of a borehole packer}

\shortauthors{Al Kubaisy et~al.}

\title [mode = title]{Simulating the transient poroelastic and  electrical conductivity response of a high-pressure borehole packer}




\author[1]{J. {Al Kubaisy}}[
  suffix={\href{https://orcid.org/0000-0002-7197-0691}{\mbox{\orcidlogo}}}
]
%[
%  suffix={\orcidlink{0000-0002-7197-0691}}
%]
\cormark[1]
\ead{jumanah.alkubaisy@pnnl.gov}

\author[1]{T. {Johnson}}[
  suffix={\orcidlink{0000-0003-0016-3523}}
]
\cormark[1]
\ead{tj@pnnl.gov}

\author[2]{L. {Murdoch}}[
  suffix={\orcidlink{0000-0003-2130-7792}}
]

\author[1]{J. {Burghardt}}[
  suffix={\orcidlink{0000-0002-1226-9782}}
]

% Glenn suggested moving Jeff and Larry ahead
\author[1]{G. E. {Hammond}} [
  suffix={\orcidlink{0000-0002-6903-2807}}
]

\author[1]{S. {Karra}}[
  suffix={\orcidlink{0000-0001-7847-6293}}
]

\author[1]{P. {Jaysaval}}[
  suffix={\orcidlink{0000-0003-3946-2790}}
]

\author[1]{K. M. {Rosso}}[
  suffix={\orcidlink{0000-0002-8474-7720}}
]


\credit{}

\affiliation[1]{organization={Pacific Northwest National Laboratory},
            city={Richland},
            postcode={99352}, 
            state={WA},
            country={USA}}

\affiliation[2]{organization={Clemson University},
            city={Clemson},
            postcode={29631}, 
            state={SC},
            country={USA}}

\begin{comment}
% Footnote of the second author
\fnmark[2]

% Email id of the second author
\ead{}

\ead[url]{}

\credit{}

\affiliation[2]{organization={},
            addressline={}, 
            city={},
%          citysep={}, % Uncomment if no comma needed between city and postcode
            postcode={}, 
            state={},
            country={}}

\cortext[1]{Corresponding author}

\fntext[1]{}

\end{comment}

\begin{abstract}
Stress–electrical conductivity coupling in saturated crystalline rock is well established, but the transient electrical response to borehole packer loading remains underexplored. We propose an inflatable borehole packer device equipped with surface-mounted electrodes to monitor the electrical response of the surrounding rock during loading. To evaluate this measurement concept, we develop a transient three-dimensional multiphysics model that couples fluid flow, poroelastic deformation, and electrical conduction, using a laboratory-based stress–conductivity relationship to represent stress-induced changes in bulk electrical conductivity. We simulate the time-lapse transfer resistance that would be measured by the proposed device, defined as the voltage difference between measurement electrodes divided by the injected electrical current. Packer loading produces an initial undrained increase in pore pressure, followed by diffusion-driven dissipation. As pore pressure dissipates, effective stress increases, porosity decreases, and bulk electrical conductivity declines. The sensitivity of bulk electrical conductivity to stress controls the amplitude of the electrical response. The simulations show that the transfer-resistance relaxation time is sensitive to host-rock permeability, suggesting that time-lapse measurements during the pressure hold could be used to estimate an effective near-borehole permeability. These results provide a numerical proof of concept for using the proposed device to complement conventional hydraulic measurements and improve the interpretation of coupled hydro-mechanical processes in low-permeability formations.
\end{abstract}

%\nolinenumbers
\begin{comment}
\begin{highlights}
\item Simulations show that packer inflation compresses adjacent rock, raises pore pressure, and reduces bulk electrical conductivity.

\item Following inflation, pore-pressure dissipation drives further bulk electrical conductivity decline, with a characteristic time scale governed by rock permeability (through hydraulic-diffusivity).

\item Simulated electrical transients demonstrate the potential of electrode-equipped packers to constrain in situ permeability in tight rocks.
\end{highlights}
\end{comment}
%\linenumbers

% Keywords

%\begin{NoHyper}
\maketitle
%\end{NoHyper}

% Main text
\section{Introduction}\label{sec:intro}

Subsurface fluid flow is governed by rock permeability, fluid viscosity, and the driving pressure gradient via Darcy's law. In saturated rock, poroelastic coupling links this flow to deformation: mechanical deformation generates pore-pressure gradients, and the resulting fluid redistribution alters the effective stress carried by the rock skeleton. Even in very low-permeability formations, this hydro-mechanical coupling affects subsurface engineering applications such as enhanced geothermal systems (EGS) and geological repositories for radioactive waste. During EGS circulation, for example, pressure gradients can drive fluid exchange between fractures and the tight rock matrix; simulations of an EGS Collab circulation experiment predicted this exchange at a matrix permeability of $10^{-19}\,\mathrm{m^2}$ \citep{WhiteEtAl_2021}. In geological repositories, host rock permeability helps determine how long heating-induced excess pore pressures persist and influence effective stress, as illustrated by the Opalinus Clay heater experiment at Mont Terri \citep{GensEtAl_2007}. Whether such low, finite permeabilities must be resolved in practice depends on the extent of fluid redistribution over the length and time scales of interest, and evaluating these effects requires reliable methods to characterize low-permeability rock.  
   
However, measuring permeability in very low-permeability rock remains challenging. An imposed pressure gradient can produce flow rates too small to measure reliably in steady-state permeability tests \citep{DavidEtAl_2018}. Although transient laboratory tests can quantify permeability in core samples under controlled stress conditions \citep[e.g.,][]{BraceWalshFrangos_1968}, applying these measurements at the borehole scale requires accounting for differences in in situ stress and fracture connectivity. While in situ pressure-pulse tests probe the formation directly, leakage, equipment compliance, and temperature changes can obscure the pressure response of the formation \citep{PickensEtAl_1987,Neuzil_2019}. These limitations motivate exploring alternative methods for estimating permeability in situ, including monitoring the formation's electrical response to controlled mechanical loading.

The physical basis for this electrical response lies in the sensitivity of bulk electrical conductivity to compressive stress, which has been extensively demonstrated in saturated, very low-porosity, low-permeability intrusive igneous and crystalline metamorphic rocks at the laboratory scale under steady‑state conditions \citep[e.g.,][]{Brace_1965, Brace_Orange_1966, brace_orange_1968}. In concept, increasing compressive stress reduces pore space and therefore porosity \citep{Walsh1965,Brace_1965, Ishibashi2025}, in part through the closure of compliant cracks and reduction of their aperture \citep{Barton1985,Min2004}. Crack closure may also alter the connectivity of the fluid-filled network \citep{Kajendran2026}. Because ionic current flow mediated by pore fluids is the dominant conduction mechanism in non‑metallic crystalline rocks, reductions in porosity lead to corresponding decreases in bulk electrical conductivity \citep{Archie1942,LesmesFriedman2005}. Most laboratory studies that characterize this stress–electrical conductivity relationship are performed under steady-state, drained conditions, where pore‑pressure gradients are negligible at the time measurements are collected.

However, the transient response preceding this steady state also contains valuable information about the poroelastic properties and permeability of the rock \citep{Biot1941, Biot1956, Wang2000}. A step increase in compressive stress produces a corresponding undrained rise in pore-fluid pressure \citep{RiceCleary1976, DetournayCheng1993}. As excess pore pressure subsequently dissipates under sustained loading, effective stress increases, further reducing porosity and bulk conductivity. The magnitude of this porosity change depends on the poroelastic properties, while the associated conductivity change also depends on the conductivity--stress relationship. In particular, the characteristic timescale of the transient response is governed by the rock's permeability and effective storage, together with the geometry and drainage conditions \citep{DetournayCheng1993, Wang2000}, meaning that the rate of electrical conductivity evolution reflects the permeability of the formation.

At the borehole scale, such transient poroelastic loading can be imposed by inflating a borehole packer, which applies radial mechanical stress to the borehole wall and induces coupled deformation and pore-pressure changes in the surrounding formation \citep{DetournayCheng1988}. The resulting stress redistribution and pore-pressure dissipation provide a physical basis for an evolving electrical response. Indeed, preliminary field observations during packer inflation revealed a measurable, time-dependent electrical response in the surrounding rock. These observations motivate two questions: whether transient poroelastic processes explain the observed signal, and whether its evolution can be used to estimate very low formation permeabilities in situ. Establishing a quantitative connection between these coupled processes and the measured  signal is therefore necessary to assess its value for subsurface characterization.

To address these questions, in this paper we evaluate the concept of an inflatable borehole packer equipped with surface-mounted electrodes by developing a three-dimensional multiphysics modeling framework. The framework couples fluid flow, poroelastic deformation, and electrical conduction through a laboratory-based stress--electrical conductivity relationship. We simulate the time-lapse transfer resistance that would be measured by the device, defined as the voltage difference between measurement electrodes divided by the injected electrical current. Our objective is to identify the controls on the amplitude and time scale of this response and assess its sensitivity to in situ permeability. The simulations provide a numerical proof of concept for permeability estimation using electrical monitoring during packer loading; experimental validation of this proposed application remains necessary.

The remainder of the paper is organized as follows. Section~\ref{sec:approach} summarizes the modeling framework implemented in PFLOTRAN, including the governing equations and constitutive relationships for coupled poroelastic deformation, fluid flow, and electrical conductivity. Section~\ref{sec:varification_model} verifies the coupled flow, mechanics, and electrical model by comparing the simulated transient transfer resistance with a reference analytical solution derived from Terzaghi's one-dimensional consolidation problem. Section~\ref{sec:conceptual_model} describes the conceptual model, including geometry, boundary conditions, and parameterization. Section~\ref{sec:results} presents the simulated transient responses in pore-pressure, deformation, and electrical potential observables. Sections~\ref{sec:discussion} and \ref{sec:conclusion} provide discussion and concluding remarks.

\section{Approach}\label{sec:approach}

We simulate the coupled poroelastic response of a borehole packer inflation test and the associated time-lapse electrical response using the multiphysics capabilities in PFLOTRAN \citep{pflotran_repo, lichtner_2015, Jaysaval_2026}. The model resolves (i) transient single-phase flow in a porous medium, (ii) quasi-static linear poroelastic deformation, and (iii) quasi-static electrical potential field response computed from the evolving bulk conductivity field 
\citep{DeyMorrison1979,Coggon1971,Spitzer1995,Ruecker2006,JOHNSON2017}. The hydro--mechanical coupling follows Biot poroelasticity, and the electrical model is linked to the hydro--mechanical state through a user specified linear electrical conductivity--stress relationship appropriate for the in-situ stress state \citep{Brace_1965}.

\subsection{Governing equations}

\paragraph{Flow model.}
For fully saturated, single-phase flow, conservation of fluid mass is
\begin{equation}
\frac{\partial(\rho_f\phi)}{\partial t}
+
\nabla\cdot(\rho_f\mathbf{q})
=
Q_w,
\label{eq:mass_conservation}
\end{equation}
where $\rho_f$ is the fluid density, $\phi$ is the  porosity,
and $Q_w$ is the fluid mass source or sink term.
The Darcy flux $\mathbf{q}$ is
\begin{equation}
\mathbf{q}
=
-\frac{k}{\mu_f}
\left(\nabla p-\rho_f\mathbf{g}\right),
\label{eq:darcy_equation}
\end{equation}
where $k$ is the intrinsic permeability, $\mu_f$ is the fluid viscosity,
$p$ is the pore-pressure, and $\mathbf{g}$ is the gravitational
acceleration vector.

\paragraph{Poroelasticity model.}
Under small-strain, quasi-static conditions, conservation of linear
momentum reduces to
\begin{equation}
\nabla\cdot\boldsymbol{\sigma}
+
\rho_b\mathbf{g}
=
\mathbf{0},
\label{eq:balance_momentum}
\end{equation}
where $\boldsymbol{\sigma}$ is the total Cauchy stress tensor, $\rho_b$
is the bulk density, and $\mathbf{g}$ is the gravitational acceleration
vector. For an isotropic linear poroelastic
material, changes from the initialized state satisfy
\begin{equation}
\Delta\boldsymbol{\sigma}
=
\lambda\,\Delta\varepsilon_v\,\mathbf{I}
+
2G\,\Delta\boldsymbol{\varepsilon}
-
b\,\Delta p\,\mathbf{I},
\label{eq:stress_strain}
\end{equation}
where $\lambda$ and $G$ are the drained Lam\'e parameters, $\boldsymbol{\varepsilon}$ is the small-strain tensor, $\varepsilon_v = \operatorname{tr}(\boldsymbol{\varepsilon})$ is the volumetric strain, $\mathbf{I}$ is the second-order identity tensor, $b$ is the Biot coefficient, and $\operatorname{tr}$ is the trace operator. The sign convention is positive for tensile stress and extensional strain. The effective stress is defined by
\begin{equation}
\boldsymbol{\sigma}'=\boldsymbol{\sigma}+bp\mathbf{I}.
\end{equation}

\paragraph{Poroelastic coupled model.}
Lagrangian porosity is the current pore volume per unit reference bulk
volume. For a homogeneous solid constituent, its change is given by
\citet{coussy_2004}
\begin{equation}
\Delta\phi
=
b\,\Delta\varepsilon_v
+
\frac{b-\phi^0}{K_s}\,\Delta p,
\label{eq:lagrangian_porosity_increment}
\end{equation}
where $\phi^0$ is the reference porosity and $K_s$ is the solid grain
bulk modulus. Linearizing the fluid mass accumulation about the
initialized state gives
\begin{equation}
\frac{1}{\rho_f^0}
\frac{\partial(\rho_f\phi)}{\partial t}
\simeq
b\,\frac{\partial\varepsilon_v}{\partial t}
+
\left(\phi^0 c_f+\frac{b-\phi^0}{K_s}\right)
\frac{\partial p}{\partial t}
=
b\,\frac{\partial\varepsilon_v}{\partial t}
+ \frac{1}{M} \frac{\partial p}{\partial t}
,
\label{eq:linearized_fluid_storage}
\end{equation}
where $\rho_f^0$ is the reference fluid density, $c_f=(1/\rho_f)(\partial\rho_f/\partial p)$ is the isothermal fluid compressibility evaluated at the reference state, and $M$ is the Biot modulus. The first term on the right-hand side represents the change in fluid mass due to volumetric deformation, and the second represents the change due to pore-pressure at fixed strain. Volumetric deformation therefore affects flow by changing the pore volume available for fluid storage, while pore-pressure affects deformation through the Biot stress term in Eq.~\eqref{eq:stress_strain}. Eq. \eqref{eq:linearized_fluid_storage} is rewritten from the standard Biot storage relation \citep[Eq.~(3), Eq.~(4), and Eq.~(10)]{KimTchelepiJuanes2011}.

\begin{figure}
\centering
\includegraphics[scale=0.8,trim={0cm 0cm 0cm 0cm},clip]{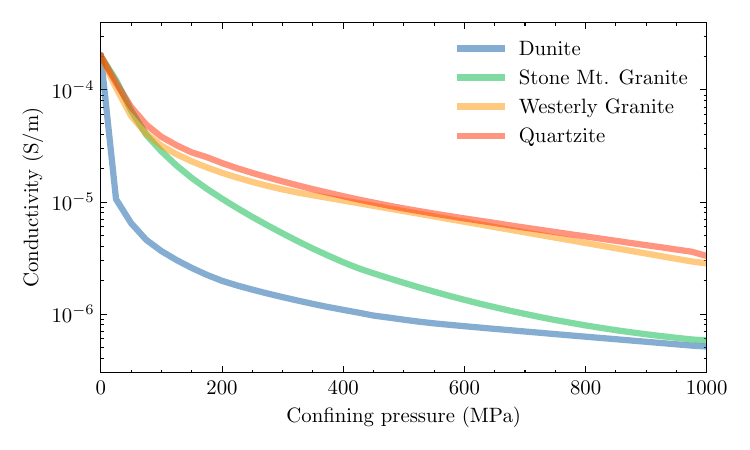}
\caption{Bulk electrical conductivity as a function of confining pressure for four rock types, obtained by digitizing the resistivity measurements of \citet{Brace_Orange_1966} and taking their reciprocals. The conductivity sensitivity $s$ at the assumed in situ stress is estimated over the confining-pressure interval from 50 to 70~MPa as $s = \partial \sigma_e/\partial p_c = -(1/\rho^2)(\partial \rho/\partial p_c) \approx -(1/\rho^2)(\Delta \rho/\Delta p_c)$, where $\rho$ is electrical resistivity and $p_c$ is confining pressure.}
\label{fig:conductivity_vs_press_brace}
\end{figure}

\paragraph{Stress-dependent electrical conductivity model.}
We define the mean effective stress as
\begin{equation}
\sigma_v'
=
\frac{1}{3}\operatorname{tr}(\boldsymbol{\sigma}').
\label{eq:mean_effective_stress}
\end{equation}
Here, $\operatorname{tr}(\boldsymbol{\sigma}')$ denotes the trace of the
effective stress tensor, equal to the sum of its three normal stress
components. We estimate the sensitivity of bulk electrical conductivity to changes
in mean effective compression using conductivity curves derived from the
laboratory measurements of \citet{Brace_Orange_1966}.
Figure~\ref{fig:conductivity_vs_press_brace} shows bulk conductivity as
a function of confining pressure for four rock types. For the rock type
modeled, we estimate this sensitivity using the slope of the conductivity 
curve over the confining-pressure interval. The bulk conductivity is then updated as
\begin{equation}
\sigma_e
=
\sigma_{e,0}
+
s\,\bigl(\sigma'_{v,0}-\sigma'_v\bigr).
\label{eq:brace_increment}
\end{equation}
where $\sigma_{e,0}$ is the initial bulk conductivity, $s$ is the laboratory-derived conductivity slope with respect to compressive confining pressure. The difference $\sigma'_{v,0}-\sigma'_v$ is the change in mean effective compression relative to the initial in situ state and is positive when the rock becomes more compressed.

\paragraph{Electrical potential model.}
For a given bulk electrical conductivity field $\sigma_e(\mathbf{r},t)$,
the quasi-static electrical potential $V$ satisfies
\begin{equation}
\nabla \cdot \left( \sigma_e \nabla V \right)
=
- I\,\delta\!\left(\mathbf{r}-\mathbf{r}_s\right),
\label{eq:ert_poisson}
\end{equation}
where $I$ is the injected current and $\mathbf{r}_s$ is the source electrode location.

We simulate four-electrode measurements by injecting current at electrode A,
withdrawing it at electrode B, and measuring the potential difference
between electrodes M (positive) and N (negative). Let $V_{AM}$ and $V_{AN}$
denote the potentials at M and N due to the source at A, and let $V_{BM}$
and $V_{BN}$ denote the potentials at M and N due to the sink at B.
By superposition, the measured potential difference is
\begin{equation}
V_T
=
(V_{AM}+V_{BM})-(V_{AN}+V_{BN}).
\label{eq:voltage_difference}
\end{equation}
The transfer resistance is
\begin{equation}
R(t)=\frac{V_T(t)}{I}.
\label{eq:total_potential}
\end{equation}
For the applied current of $1\,\mathrm{A}$, the numerical value of
$R$ in ohms equals that of $V_T$ in volts.

\subsection{Coupled solution strategy and numerical implementation}
A sequential coupling strategy is employed to advance the flow, mechanics, and electrical subproblems within each time step. First, the flow equations, Eq.~\eqref{eq:mass_conservation}--\eqref{eq:darcy_equation}, are solved implicitly to update $p$. Second, the mechanics problem, Eq.~\eqref{eq:balance_momentum}--\eqref{eq:stress_strain}, is solved using the updated pore-pressure through Biot's effective stress, yielding updated displacement, strain, and stress fields. Third, the bulk electrical conductivity $\sigma_e$ is updated using the change in effective stress computed in the mechanics step, according to Eq.~\eqref{eq:brace_increment}. Fourth, the ERT forward problem, Eq.~\eqref{eq:ert_poisson}, is evaluated for the specified electrode array and current-injection schedule to generate predicted potentials. Finally, to close the sequential coupling loop, the porosity field used in the next flow step is updated by incorporating the volumetric strain from the preceding mechanics solve, ensuring that deformation-induced pore-volume changes feed back into subsequent pressure evolution \citep{Burghardt_2017, KimTchelepiJuanes2011, alkubaisy_2026_arx}.

\begin{figure}
\centering
\includegraphics[scale=0.35,trim={0cm 6cm 0cm 6cm},clip]{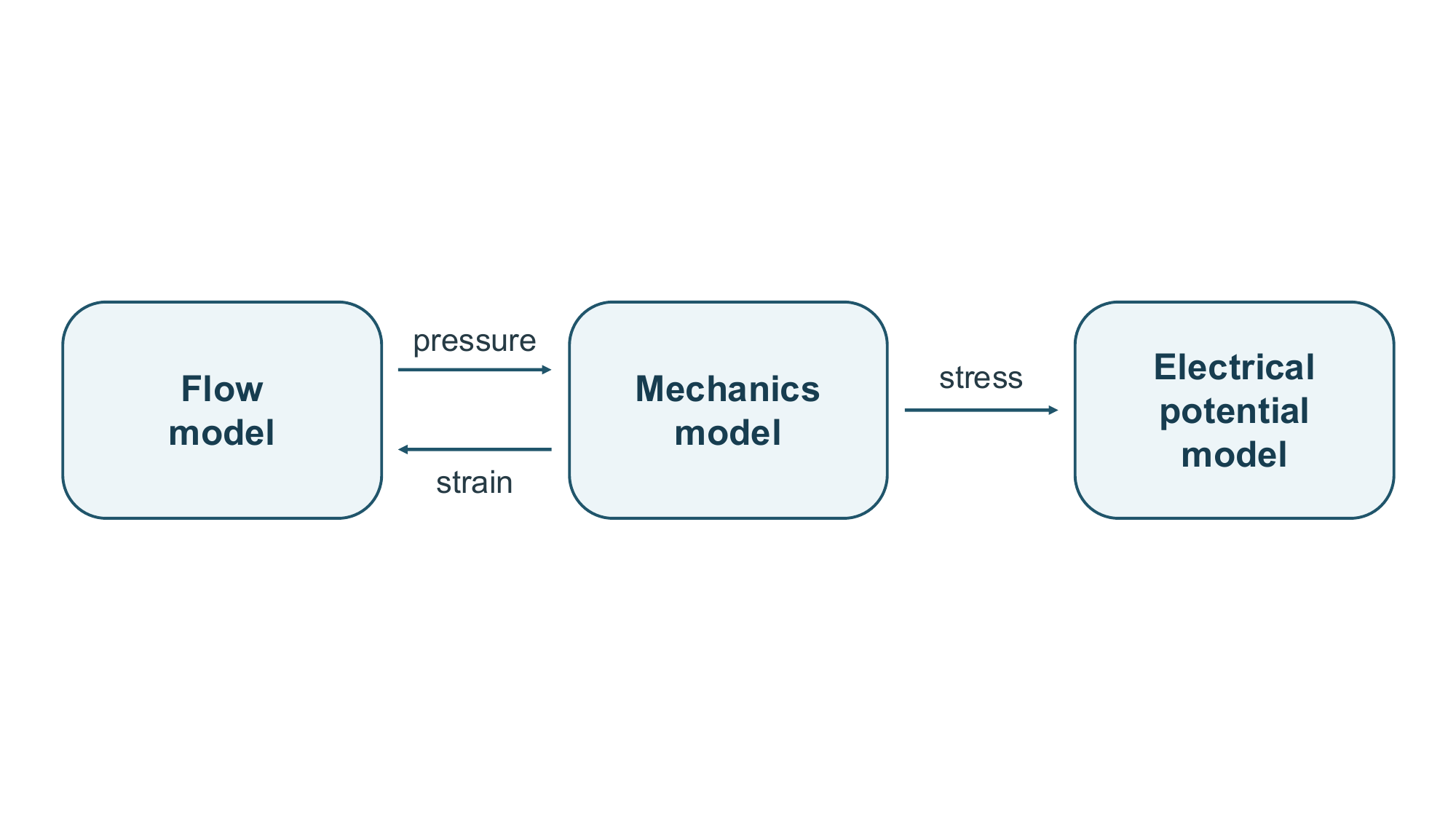}
\caption{Variables exchanged during flow--mechanics--electrical process coupling in the simulation of packer inflation.}
\label{fig:process_model}
\end{figure}

In the described implementation, PFLOTRAN discretizes flow and electrical potential with a finite-volume formulation on a Voronoi mesh, while the mechanics equations are solved on a finite-element mesh. Coupling terms—pore pressure to mechanics, volumetric strain to flow, and effective stress to ERT—are transferred between the relevant meshes at each time step using the PFLOTRAN dual-mesh workflow \citep{pflotran_repo, Jaysaval_2023, Jaysaval_2026, alkubaisy_2026_arx}. Stability and accuracy are maintained through consistent exchange of these coupling terms between subproblems (Fig.~\ref{fig:process_model}) and by selecting time steps that resolve the coupled transient response.

The electrical potential model in PFLOTRAN was verified against
analytical and numerical benchmarks \citep{Jaysaval_2023}. The
poroelastic formulation in PFLOTRAN was verified against analytical
and semi-analytical solutions, including a mechanical benchmark
that compared the computed stresses around a circular hole with
the analytical Kirsch solution \citep{alkubaisy_2026_arx}.
Building on these studies, Section~\ref{sec:varification_model}
verifies the coupled flow, mechanics, and electrical model by
comparing the simulated transient transfer resistance with a
reference solution derived from Terzaghi's one-dimensional
consolidation solution.

% Jeff's suggestion: include a verification of calculated electrical response based on Terzaghi's analytical pressure
\section{Verification}
\label{sec:varification_model}

We use Terzaghi's one-dimensional consolidation problem to verify the implementation of the stress-dependent electrical conductivity update in PFLOTRAN's coupled flow--mechanics--electrical model. Terzaghi's analytical excess pore-pressure solution is used to calculate the mean effective-stress increment. The proposed conductivity--stress relation then yields a closed-form expression for bulk electrical conductivity in term of Terzaghi's analytical excess pore-pressure solution, from which the corresponding electrical resistance is obtained by integration. The derivation and analytical expressions are given in Appendix~\ref{app:terzaghi_verification}.

\begin{figure}
  \centering
  % (a) Mesh and electrodes
  \begin{subfigure}[b]{0.55\linewidth}
    \centering
    \IfFileExists{figs/visualize_electrodes_closer.pdf}{%
      \includegraphics[scale=0.08,
        trim={47cm 18cm 30cm 25cm},clip]{figs/visualize_electrodes_closer.pdf}%
    }{%
      \fbox{\parbox[c][0.7\linewidth][c]{\linewidth}{%
        \centering Mesh and electrode locations}}%
    }
    \caption{}
    \label{fig:veri_mesh}
  \end{subfigure}\hfill
  % (b) Pressure
  \begin{subfigure}[b]{0.45\linewidth}
    \centering
    \includegraphics[scale=0.65,
      trim={0.25cm 0.3cm 0.25cm 1.5cm},clip]{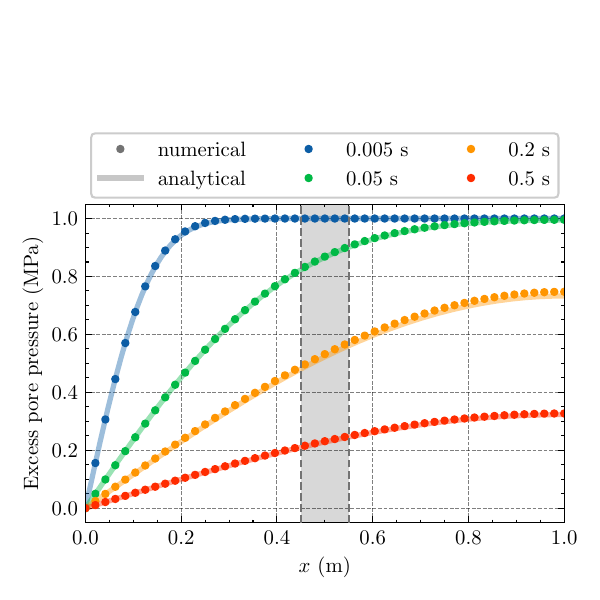}
    \caption{}
    \label{fig:veri_press}
  \end{subfigure}

  \par\medskip

  % (c) Conductivity
  \begin{subfigure}[b]{0.5\linewidth}
    \centering
    \includegraphics[scale=0.65,
      trim={0.25cm 0.3cm 0.25cm 1.5cm},clip]{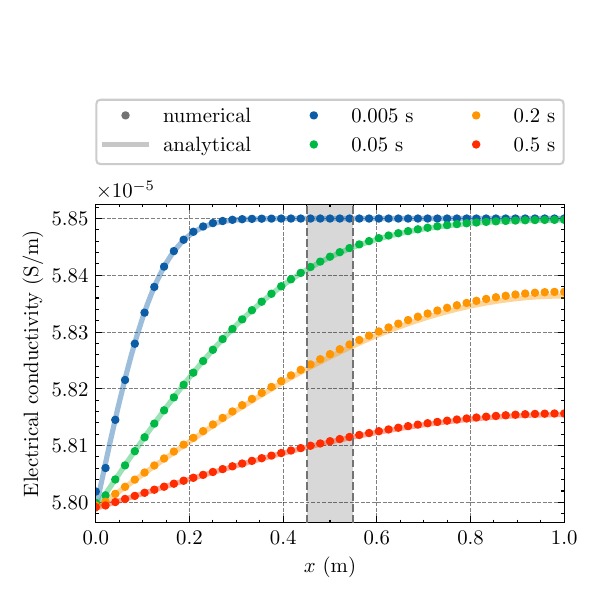}
    \caption{}
    \label{fig:veri_cond}
  \end{subfigure}\hfill
  % (d) Resistance
  \begin{subfigure}[b]{0.5\linewidth}
    \centering
    \includegraphics[scale=0.65,
        trim={0cm 0.4cm 0.25cm 1cm},clip]{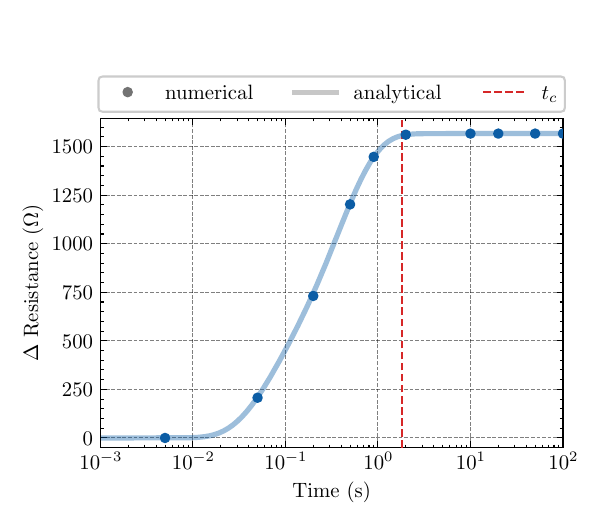}%
    \caption{}
    \label{fig:veri_res}
  \end{subfigure}
  \caption{Verification results for the coupled flow--mechanics--electrical model using Terzaghi's one-dimensional consolidation problem. (a) Computational mesh and electrode locations. (b) Excess pore pressure and (c) bulk electrical conductivity along the column at selected times. The gray bands in panels (b) and (c) mark the interval between the potential electrodes $M$ and $N$. (d) Change in transfer resistance as a function of time on a logarithmic axis. In panels (b)--(d), symbols denote PFLOTRAN results and solid lines denote the analytical solutions described in Appendix~\ref{app:terzaghi_verification}.}
  \label{fig:verification_model}
\end{figure}

The applied axial load produces an immediate undrained rise in pore pressure within the column, consistent with Terzaghi's one-dimensional consolidation solution. Excess pore pressure then dissipates from the drained end ($x=0$). As the rock skeleton carries more of the applied load, the mean effective stress increases. For the prescribed conductivity--stress slope (Fig.~\ref{fig:conductivity_vs_press_brace}), this increase in effective stress reduces the bulk electrical conductivity according to Eq. \eqref{eq:brace_increment}. Table~\ref{tab:terzaghi_ert_params} lists the parameters used in the verification model. The transfer resistance consequently rises by approximately $1.6\,\mathrm{k}\Omega$ and levels off as excess pore pressure dissipates and the column approaches its new drained equilibrium. The calculated characteristic relaxation time is $t_c = 1.8\,\mathrm{s}$ (computed using Eq.~\eqref{eq:app_pressure_diffusion_timescale}, see Appendix~\ref{app:fixed_stress_storage}), in close agreement with the time at which the simulated transfer resistance levels off. The simulated pressure and conductivity profiles and the transfer resistance history closely follow the analytical solutions (Fig.~\ref{fig:verification_model}).

\section{Packer inflation conceptual model}
\label{sec:conceptual_model}
\subsection{Geometry}

\begin{figure}[!p]
  \centering
  \begin{subfigure}{1\textwidth}
    \centering
    \includegraphics[scale=0.08,trim={5cm 0cm 0cm 14cm},clip]{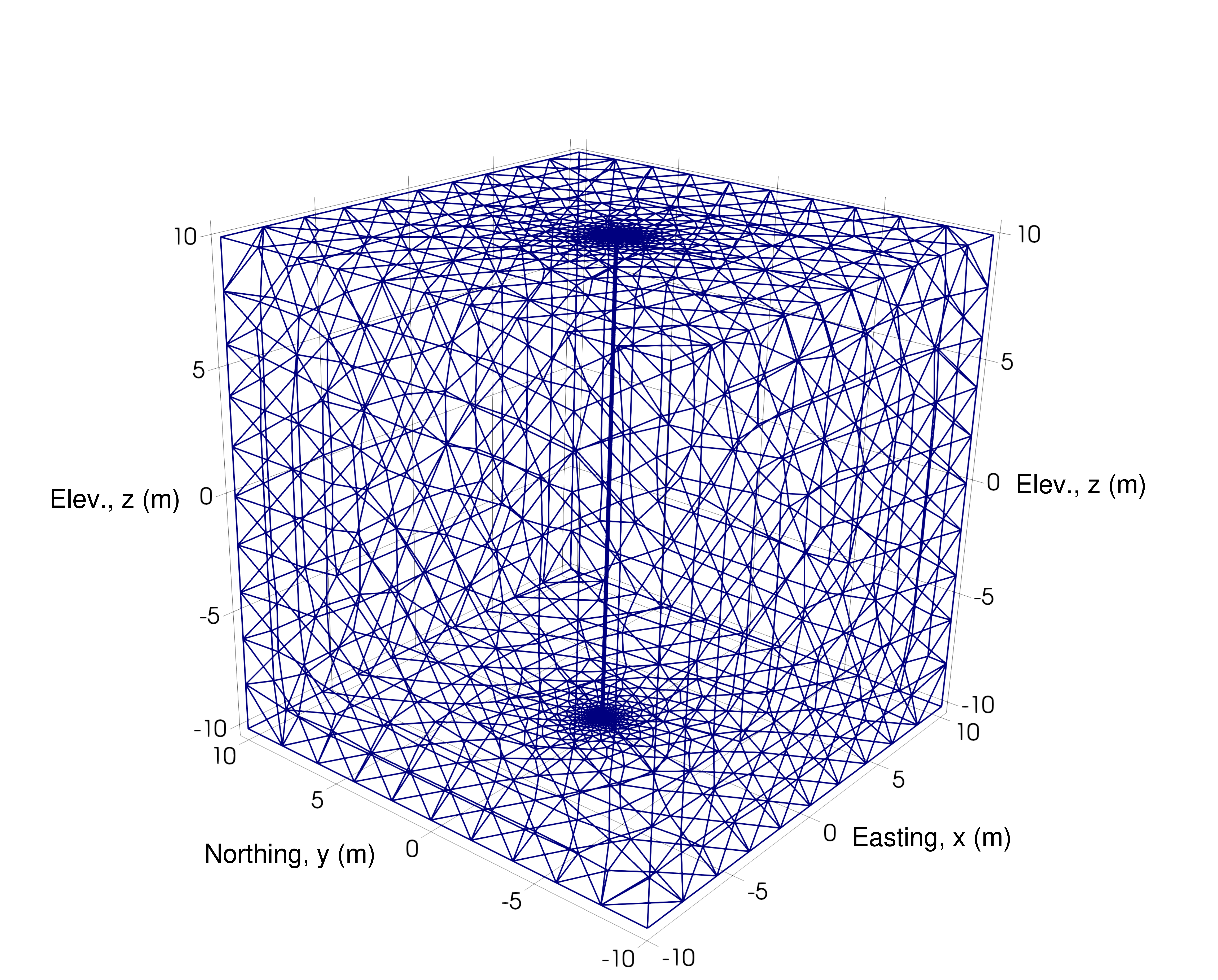}
    \vspace{2mm}
    \caption{}
    \label{fig:3d_model_outline}
  \end{subfigure}
  \hfill \hfill \vspace{2mm}
  \begin{subfigure}{\textwidth}
    \centering
    \includegraphics[scale=0.09,trim={8cm 0cm 11cm 0cm},clip]{figs/packer_electrodes.pdf}
    \caption{}
    \label{fig:3d_model_closeup}
  \end{subfigure}
\caption{(a) Three-dimensional tetrahedral mesh of the host rock domain, with local refinement around the vertical borehole. (b) Close-up cross section through the $1\,\mathrm{m}$-long packer interval. The cylindrical packer surface is overlaid within the hollow borehole. The five green markers indicate the proposed surface-mounted electrode positions on the device, arranged axially at a fixed azimuth along the borehole wall. For the configuration shown, the simulation represents $A$ and $B$
as the point current source and sink, respectively, and evaluates the electrical potential at $M$ and $N$.}
  \label{fig:3d_model}
\end{figure}

A three-dimensional, field-scale model represents packer inflation
in an isotropic poroelastic host rock containing a single vertical
borehole (Fig.~\ref{fig:3d_model}). The computational domain is a
$20\,\mathrm{m}\times 20\,\mathrm{m}\times 20\,\mathrm{m}$ block of
rock. Only the host rock is meshed, and the borehole is represented
as a continuous cylindrical void of radius $r_p=48.05\,\mathrm{mm}$
extending through the full height of the domain. A $1\,\mathrm{m}$-long
segment of the borehole wall defines the packer interval, with
open-hole sections above and below. The inflation pressure is applied
as a boundary traction on the borehole wall within the packer interval
(Section~\ref{ssec:packer_inflation}).

The mesh is locally refined around the borehole, particularly near
the packer interval, to resolve steep gradients in pore pressure and
stress during inflation and subsequent pore-pressure dissipation.
Element sizes increase with radial distance from the borehole to
reduce computational cost while maintaining high resolution near the
packer (Fig.~\ref{fig:3d_model_outline}). Material properties and model
parameters used in the coupled simulations are listed in
Table~\ref{tab:model_setup}.

% satish suggested improving this
\begin{figure}%[!htbp]
  \centering
  \begin{subfigure}[t]{0.6\textwidth}
    \centering
    \includegraphics[scale=0.51,trim={0cm 0cm 0cm 0cm},clip]{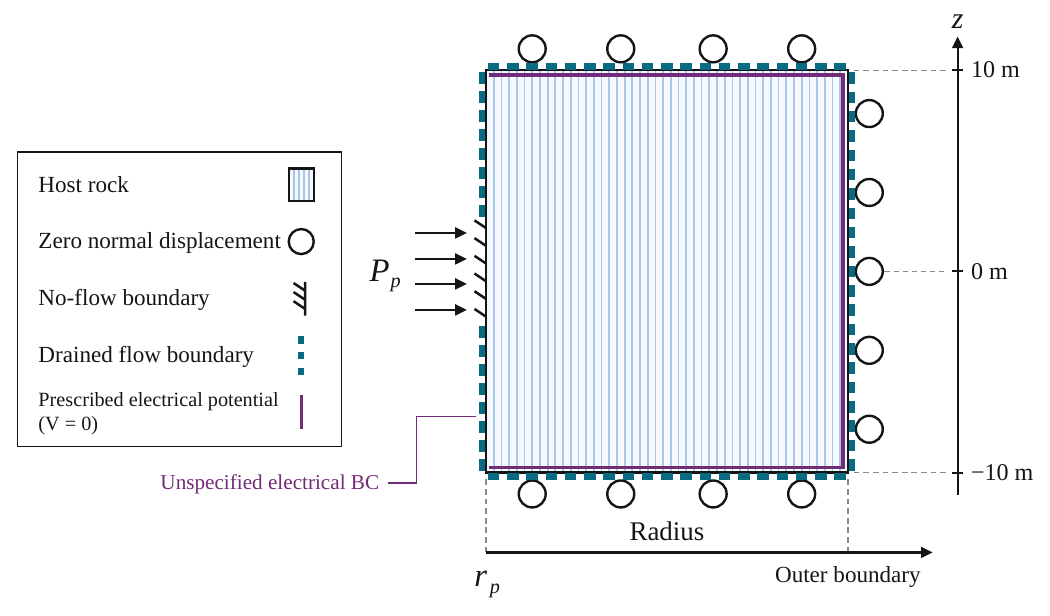}
    \caption{}
    \label{fig:sketch}
  \end{subfigure}\hfill\hfill
  \begin{subfigure}[t]{0.4\textwidth}
    \centering
    \includegraphics[scale=0.72,trim={0.2cm 0.37cm 0.3cm 0.3cm},clip]{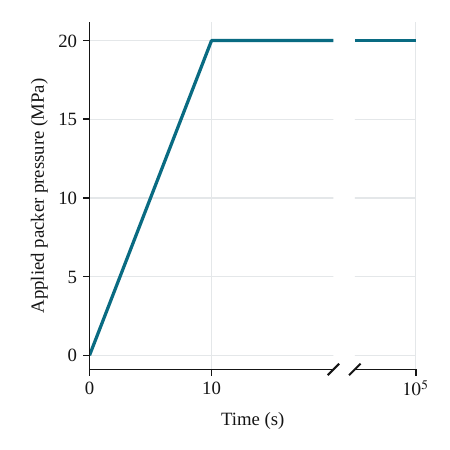}
    \caption{}
    \label{fig:pressure_ramp_up}
  \end{subfigure}
  \caption{(a) Schematic of the packer inflation model setup for coupled flow--mechanics--electrical processes showing the dimensions and boundary conditions. The 1~m packer interval is centered at $z=0$ and shown enlarged for clarity. (b) Packer pressurization schedule. The applied pressure increases linearly from 0 to 20~MPa over the first 10~seconds and held unchanged until the end of the simulation.}
  \label{fig:conceptual_model}
\end{figure}

%\FloatBarrier

\subsection{Boundary conditions and initialization}
\paragraph{Flow.}
The pore pressure in the host rock is initialized to the hydrostatic
distribution $p_0(z)$. Hydrostatic Dirichlet conditions, $p=p_0(z)$,
are imposed on the outer boundaries to maintain the far-field pressure
distribution. The same condition is prescribed on the borehole wall
above and below the packer interval to represent hydraulic communication
with the fluid in the open-hole sections. Within the packer interval,
the borehole wall is assigned a no-flow condition to represent the
hydraulic seal formed by the seated packer (Fig.~\ref{fig:sketch}).

\paragraph{Mechanics.}
Because the borehole radius is small relative to the model dimensions and packer-induced deformation is expected to be localized near the borehole wall and to decay rapidly with distance \citep{Jaeger_2007}, the outer boundaries are placed sufficiently far from the packer interval to approximate far-field conditions. The lateral boundaries are $10\,\mathrm{m}$ from the centered borehole axis, a distance greater than $200$ times the borehole radius. Accordingly, zero normal displacement (Dirichlet) boundary conditions are applied on the outer boundaries.

The model is initialized using hydro--mechanical equilibrium with the imposed far-field conditions. We further assume that the borehole was drilled sufficiently long before the packer test such that drilling-induced transients---including local stress redistribution and pore-pressure diffusion---have decayed. Under this assumption, the formation is taken to be in a quasi-steady state at the start of the simulation.

\paragraph{Electrical.}
The ERT forward problem is solved with a fixed reference potential
of zero (Dirichlet condition) on the outer boundaries. These boundaries
are placed far from the current electrodes to minimize their influence
on the computed potentials near the packer. At the borehole wall, the only imposed electrical inputs are a localized current source and sink at the locations of the packer-mounted current electrodes. The computed potential is sampled at the points where the potential electrodes on the packer surface contact the rock.

\subsection{Packer inflation} \label{ssec:packer_inflation}
Packer inflation is modeled by prescribing a time-dependent, spatially uniform normal traction on the cylindrical packer--rock interface. The traction is compressive and is ramped linearly from 0 to a maximum value of $p_{p,\max}=20~\mathrm{MPa}$ over the first $10$ seconds, after which it is held constant for the remainder of the simulation. Fig. ~\ref{fig:sketch} and \ref{fig:pressure_ramp_up} illustrate the model configuration and the imposed loading history, respectively.

\begin{table}
\centering
\caption{Model parameters used in the borehole packer inflation simulation.}
\label{tab:model_setup}
\setlength{\tabcolsep}{25pt}
\begin{tabular}{lll}
\hline
Parameter & Value & Unit \\
\hline
\multicolumn{3}{l}{\textit{Geometry}}\\
Domain length, $L_x$     & 20 & m \\
Domain width, $L_y$      & 20 & m \\
Domain height, $L_z$     & 20 & m \\
Borehole diameter, $2r_b$ & 96.1 & mm \\
Packer diameter, $2r_p$   & 96.1 & mm \\
Packer interval height, $L_p$ & 1 & m \\
\hline
\multicolumn{3}{l}{\textit{Flow model}}\\
Permeability, $k$ & 1.e-18 & m$^2$ \\
Porosity, $\phi$  & 0.01 & -- \\
Fluid viscosity, $\mu$ & 6.6e-4 & Pa$\cdot$s \\
Fluid density function & IF97 & -- \\
\hline
\multicolumn{3}{l}{\textit{Mechanical model}}\\
Young's modulus, $E$ & 91 & GPa \\
Poisson's ratio, $\nu$ & 0.1 & -- \\
Biot coefficient, $b$ & 1 & -- \\
Solid density, $\rho_s$ & 2000 & kg/m$^3$ \\
Maximum applied packer pressure, $p_{p,max}$ & 20 & MPa \\
\hline
%\multicolumn{3}{l}{\textit{Mechanical model (upper/lower borehole)}}\\
%Young's modulus, $E$ & 100 & Pa \\
%Poisson's ratio, $\nu$ & 0.1 & -- \\
%Biot coefficient, $b$ & 1 & -- \\
%Solid density, $\rho_s$ & 2000 & kg/m$^3$ \\
%\hline
\multicolumn{3}{l}{\textit{ERT model}}\\
%Tortuosity constant, $a$ & 1 & -- \\
%Cementation exponent, $m$ & 1.5 & -- \\
%Saturation exponent, $n$ & 2 & -- \\
%Water conductivity, $\sigma_w$ & 0.5 & S/m \\
Baseline electrical conductivity (Westerly Granite)  & 5.85e-5 & $S/m$ \\
Brace stress conductivity slope (Westerly Granite) & -1.0206d-6 & $(S/m)/\text{MPa}$\\
Baseline electrical conductivity (Stone Mt. Granite)  & 6.54e-5 & $S/m$ \\
Brace stress conductivity slope (Stone Mt. Granite) & -1.692e-6 & $(S/m)/\text{MPa}$\\
Baseline electrical conductivity (Quartzite)  & 7.03e-5 & $S/m$ \\
Brace stress conductivity slope (Quartzite) & -1.227e-6 & $(S/m)/\text{MPa}$\\
Baseline electrical conductivity (Dunite)  & 6.47e-6 & $S/m$ \\
Brace stress conductivity slope (Dunite) & -1.0593e-7 & $(S/m)/\text{MPa}$\\
Number of electrodes, $N_e$ & 5 & -- \\
Distance between electrodes & 10 & cm \\
\hline
\multicolumn{3}{l}{\textit{Mesh and domain discretization}}\\
Number of tetrahedral elements, $N_{ele}$ & $\approx7.51$M & elements \\
Number of Voronoi cells, $N_{cv}$ & $\approx1.27$M & cells \\
Flow degrees of freedom, $N_{flow}$ & $\approx1.27$M & -- \\
Mechanical degrees of freedom, $N_{mech}$ & $\approx3.81$M & -- \\
Electrical degrees of freedom, $N_{ert}$ & $\approx1.27$M & -- \\
\hline
\end{tabular}
\end{table}

\subsection{Electrical measurements}
The proposed device would include electrodes mounted on the outer surface of the packer to contact the borehole wall. In the simulations,
the current electrodes are represented by a localized current source
and sink, and the computed electrical potential is sampled at the
locations of the potential electrodes. The measurement points (electrodes) are placed near the axial mid-plane of the packer interval on the packer wall to minimize end effects associated with the finite packer length. Near the packer ends, geometric discontinuities and localized stress and pressure gradients may alter current flow paths and bias the electrical response. The measurement points (electrodes) are placed along the borehole wall on a single azimuthal line and are uniformly spaced (Fig.~\ref{fig:3d_model_closeup}).

\FloatBarrier
\section{Numerical results}\label{sec:results}
\subsection{Flow model}
\begin{figure}
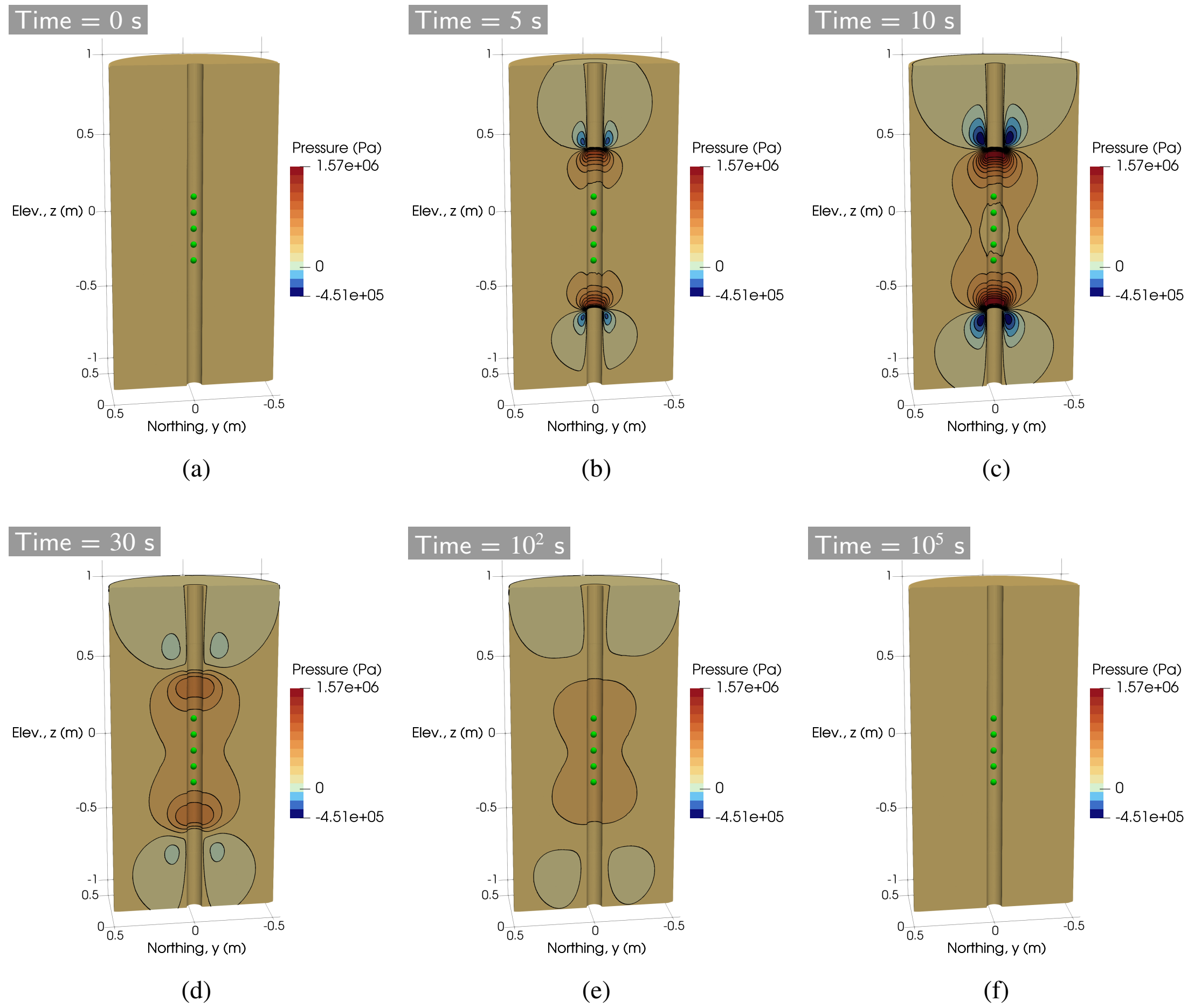

  \begin{subfigure}[t]{0.33\textwidth}
    \centering
    \OverlayGraphicLabel[
  scale=0.075,trim={58cm 12cm 50cm 11cm},clip
]{figs/press_0s_agy.pdf}{Time = $0$ s}[0.02][0.98][yshift=-3.5mm]
    \caption{}
    \label{fig:press_0s}
  \end{subfigure}\hfill
  \begin{subfigure}[t]{0.33\textwidth}
    \centering
    \OverlayGraphicLabel[
  scale=0.075,trim={58cm 12cm 50cm 11cm},clip
]{figs/press_5s_agy.pdf}{Time = $5$ s}[0.02][0.98][yshift=-3.5mm]
    \caption{}
    \label{fig:press_10s}
  \end{subfigure}\hfill
  \begin{subfigure}[t]{0.33\textwidth}
      \centering
    \OverlayGraphicLabel[
  scale=0.075,trim={58cm 12cm 50cm 11cm},clip
]{figs/press_10s_agy.pdf}{Time = $10$ s} [0.02][0.98][yshift=-3.5mm]
    \caption{}
    \label{fig:press_50s}
  \end{subfigure}\hfill
    \begin{subfigure}[t]{0.33\textwidth}
    \centering
    \OverlayGraphicLabel[
  scale=0.075,trim={58cm 12cm 50cm 11cm},clip
]{figs/press_30s_agy.pdf}{Time = $30$ s} [0.02][0.98][yshift=-3.5mm]
    \caption{}
    \label{fig:press_500s}
  \end{subfigure}\hfill
    \begin{subfigure}[t]{0.33\textwidth}
    \centering
    \OverlayGraphicLabel[
  scale=0.075,trim={58cm 12cm 50cm 11cm},clip
]{figs/press_100s_agy.pdf}{Time = $10^2$ s}[0.02][0.98][yshift=-3.5mm]
    \caption{}
    \label{fig:press_100s}
  \end{subfigure}\hfill
  \begin{subfigure}[t]{0.33\textwidth}
    \centering
    \OverlayGraphicLabel[
  scale=0.075,trim={58cm 12cm 50cm 11cm},clip
]{figs/press_1e5s_agy.pdf}{Time = $10^5$ s}[0.02][0.98][yshift=-3.5mm]
    \caption{}
    \label{fig:press_100000s}
  \end{subfigure}\hfill 
  \caption{Evolution of the pore pressure near the packer. Pore pressure increases during the loading phase (\(0\)–\(10\) seconds) and subsequently dissipates by diffusion during the hold period (\(10\)–\(10^{5}\) seconds).}
  \label{fig:3d_pressure}
\end{figure}

The applied traction increases over $10$ seconds. This loading duration is only about $0.05\%$ of the characteristic time for pressure diffusion, $t_c=2.058\times10^{4}\,\mathrm{seconds}$ ($5\,\mathrm{hours}$ and
$43\,\mathrm{minutes}$). The surrounding formation undergoes a near-undrained response: fluid cannot escape instantaneously. Pore pressure therefore rises quickly and remains concentrated near the packer interval, tracking the prescribed loading (Fig.~\ref{fig:pressure_ramp_up}).  At the end of the pressure ramp ($t=10\,\mathrm{seconds}$), the largest pore-pressure buildup occurs in the rock near the packer ends (Fig.~\ref{fig:press_10s}). The packer ends mark the transition from the no-flow boundary along the sealed interval to the prescribed hydrostatic pressure along the open borehole above and below it.

\begin{figure}
    \centering
        \includegraphics[scale=0.12,trim={8cm 18cm 23cm 30cm},clip
]{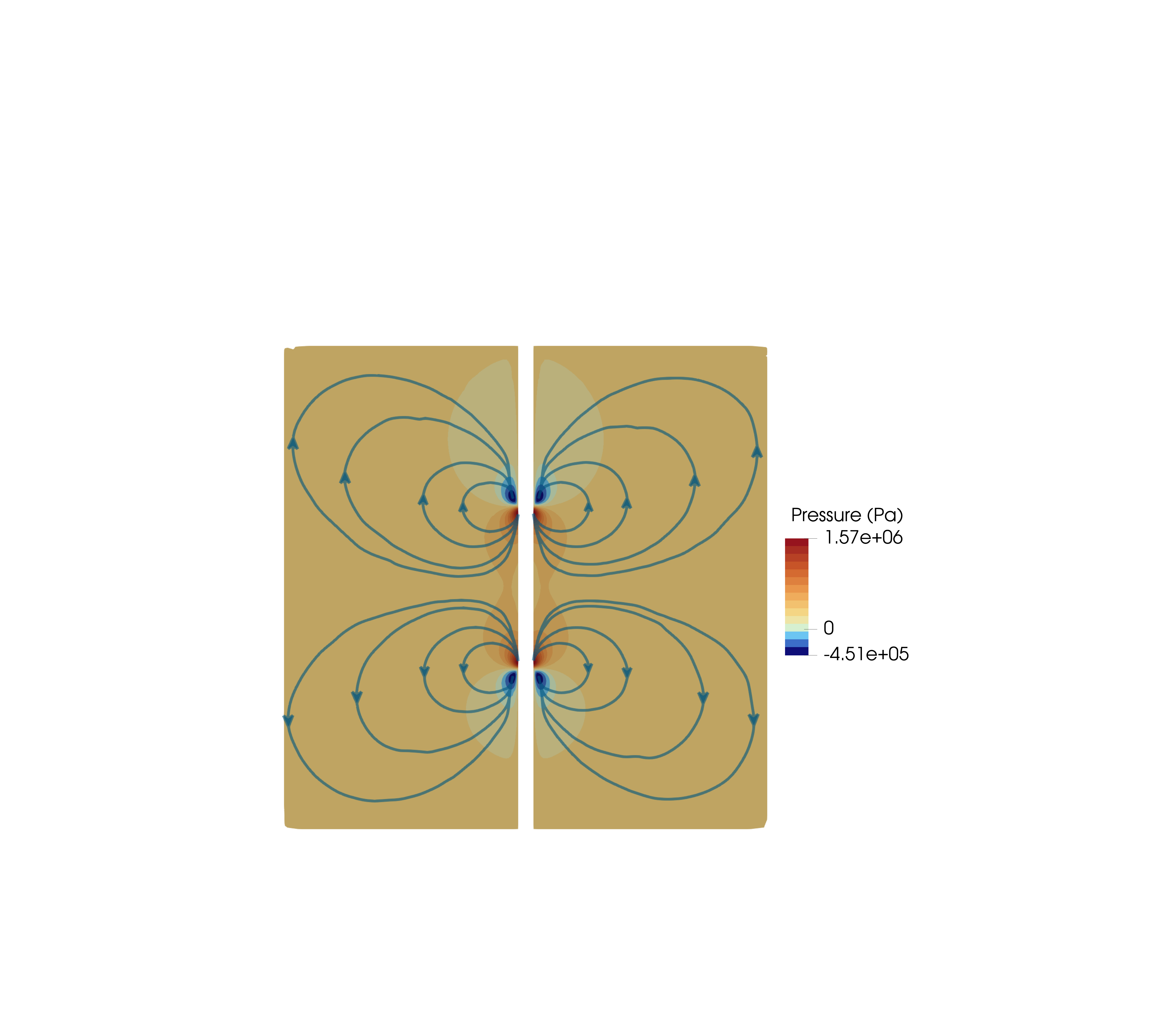}
  \caption{Two-dimensional streamlines illustrating fluid flow around the pressurized packer. At 10 seconds, flow is concentrated near the packer edges and directed toward the lower-pressure, open borehole sections above and below the packer.}
  \label{fig:streamlines}
\end{figure}

After the pressure ramp up ($t>10$ seconds), the peak pore pressure
near the packer ends declines, and the pressure gradients around the
packer become less pronounced. The computed flow streamlines show fluid dissipation toward
the open borehole sections above and below the packer
(Fig.~\ref{fig:streamlines}). This evolution is consistent with
hydraulic diffusion of the excess pore pressure generated during
packer inflation. Temporal evolution of the pressure field near the packer interval is shown in Fig.~\ref{fig:3d_pressure}.

% paraview state: packer_streamlines_2d.pvsm
% dir: /Users/alku082/mesh-workflow/examples/borehole_3d_1vol

\subsection{Mechanical response}
\begin{figure}
  \centering
  \begin{subfigure}[t]{0.33\textwidth}
    \centering
    \OverlayGraphicLabel[
scale=0.13,trim={28cm 27cm 28cm 30cm},clip
]{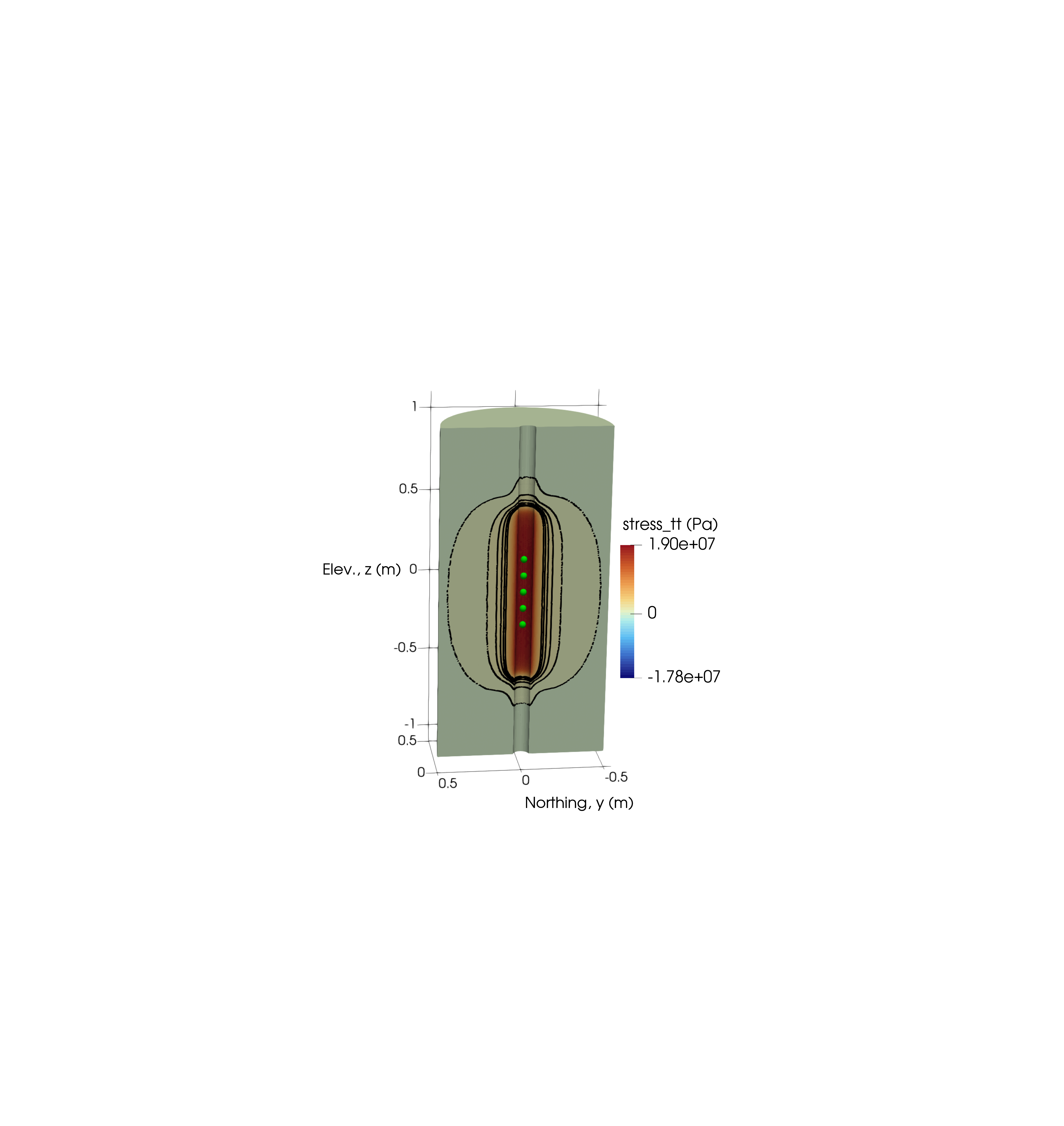}{$\sigma_{\theta \theta}$ at time = 10 s}[0.02][0.98]
    \caption{}
    \label{fig:stress_tt_10s}
  \end{subfigure}\hfill
  \begin{subfigure}[t]{0.33\textwidth}
    \centering
    \OverlayGraphicLabel[
scale=0.13,trim={28cm 27cm 28cm 30cm},clip
]{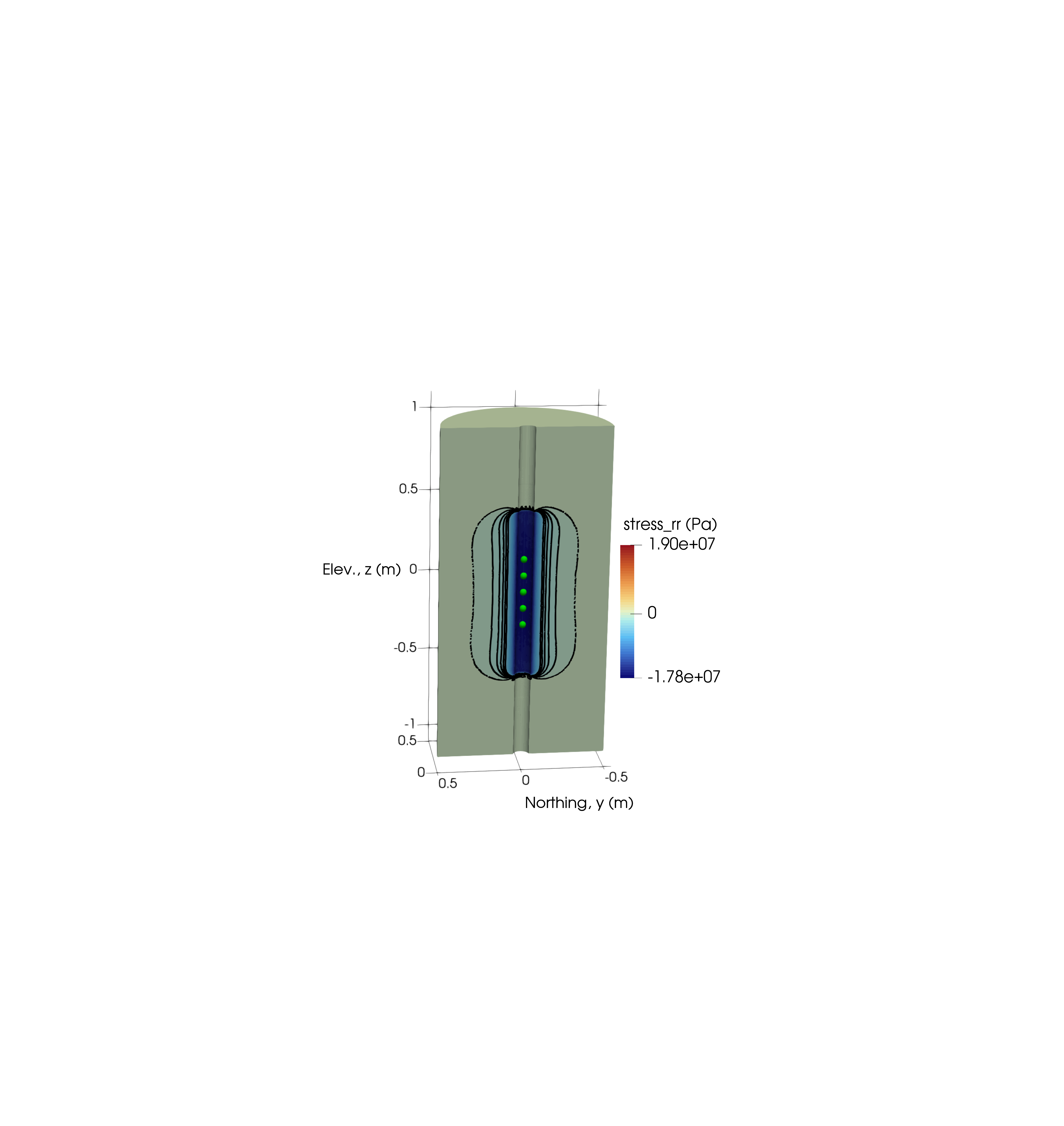}{$\sigma_{rr}$ at time = 10 s}[0.02][0.98]
    \caption{}
    \label{fig:stress_rr_10s}
  \end{subfigure}
    \begin{subfigure}[t]{0.33\textwidth}
    \centering
    \OverlayGraphicLabel[
scale=0.13,trim={28cm 27cm 28cm 30cm},clip
]{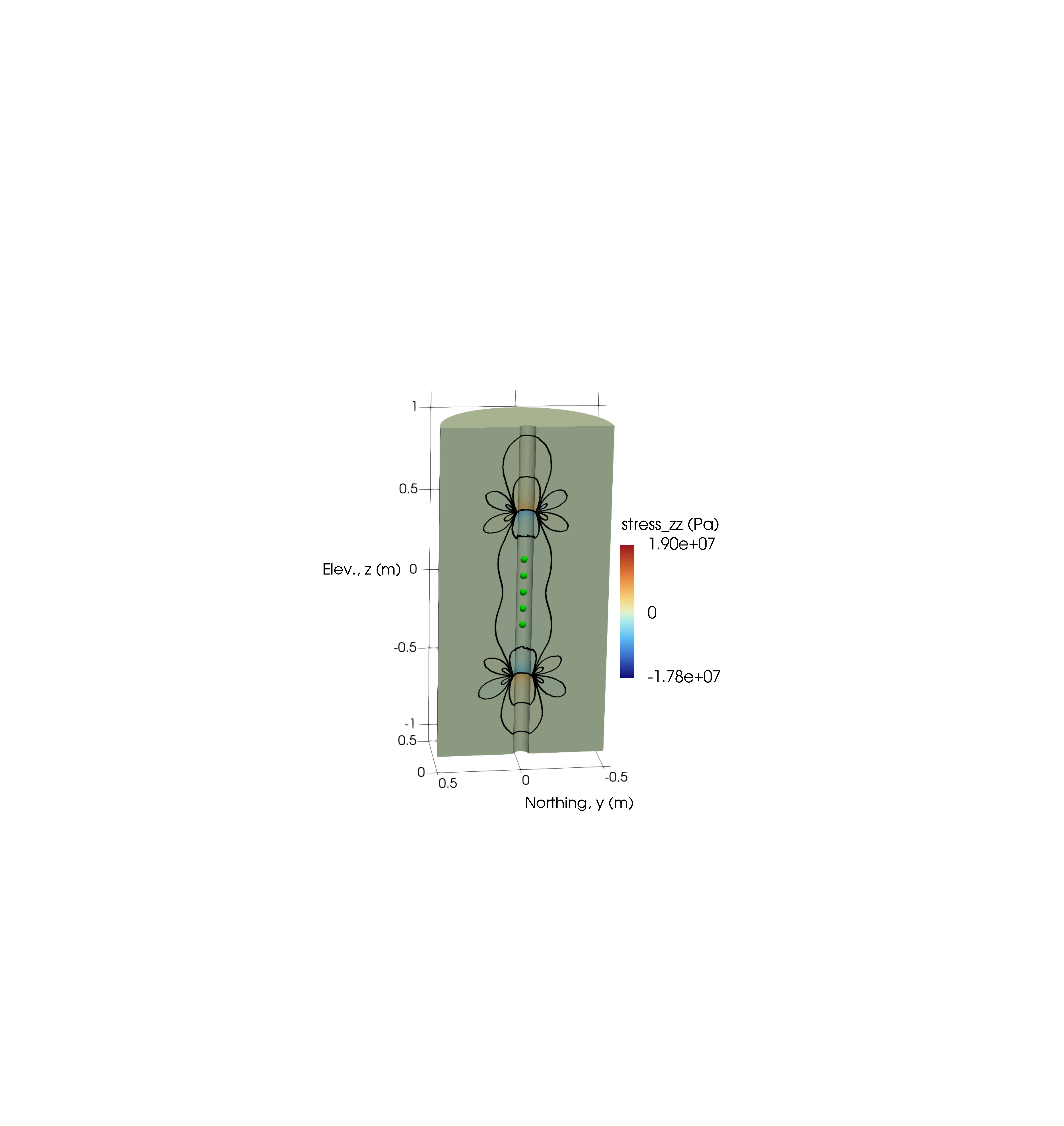}{$\sigma_{zz}$ at time = 10 s}[0.02][0.98]
    \caption{}
    \label{fig:stress_zz_10s}
  \end{subfigure}
      \begin{subfigure}[t]{0.33\textwidth}
    \centering
      \OverlayGraphicLabel[
  scale=0.13,trim={28cm 27cm 28cm 27cm},clip
]{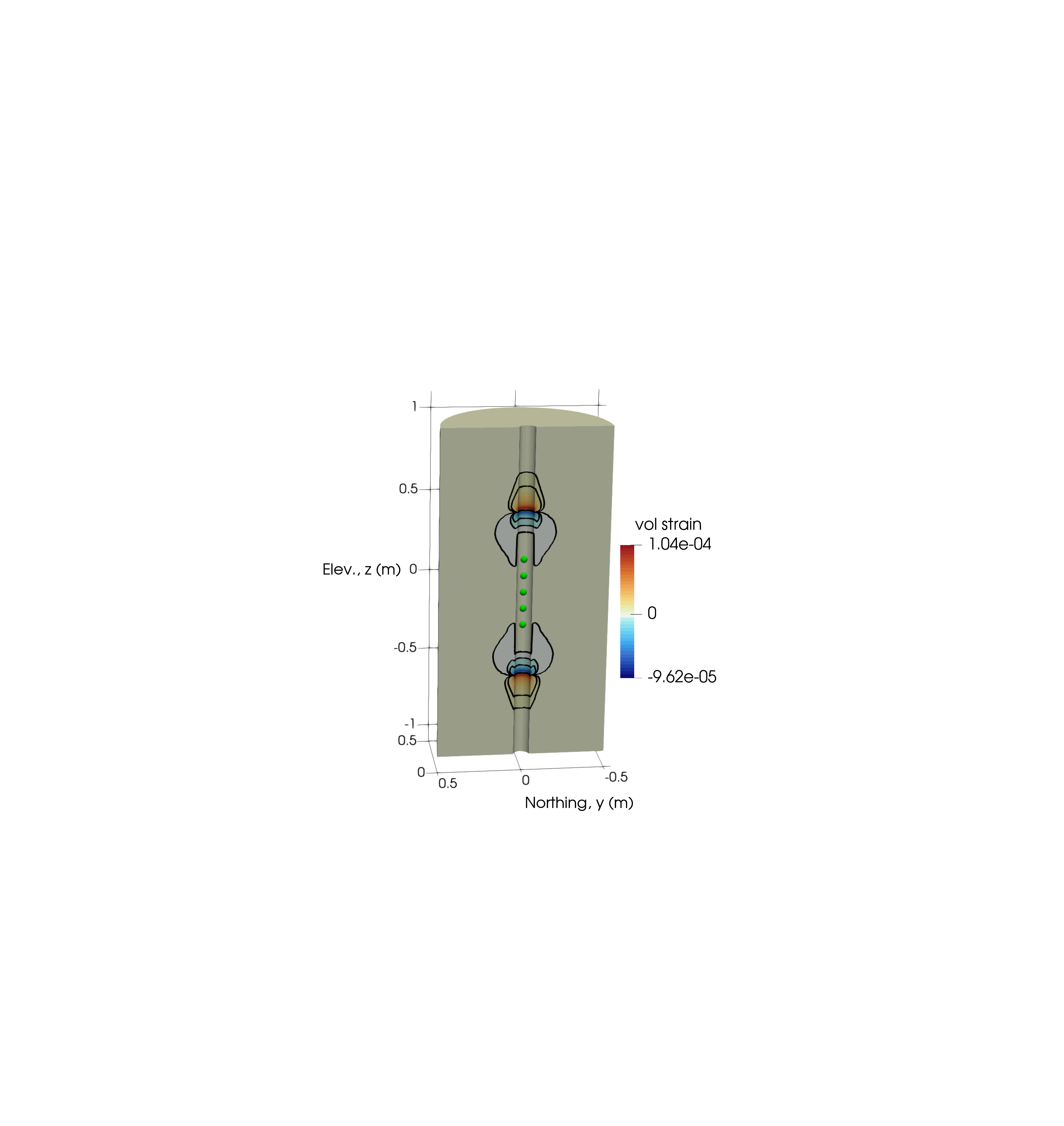}{$\varepsilon_{v}$ at time = $10$ s}[0.02][0.98][yshift=-3.5mm]
    \caption{}
    \label{fig:vstrain_10s}
  \end{subfigure}\hfill
  \begin{subfigure}[t]{0.33\textwidth}
      \OverlayGraphicLabel[
  scale=0.13,trim={28cm 27cm 28cm 27cm},clip
]{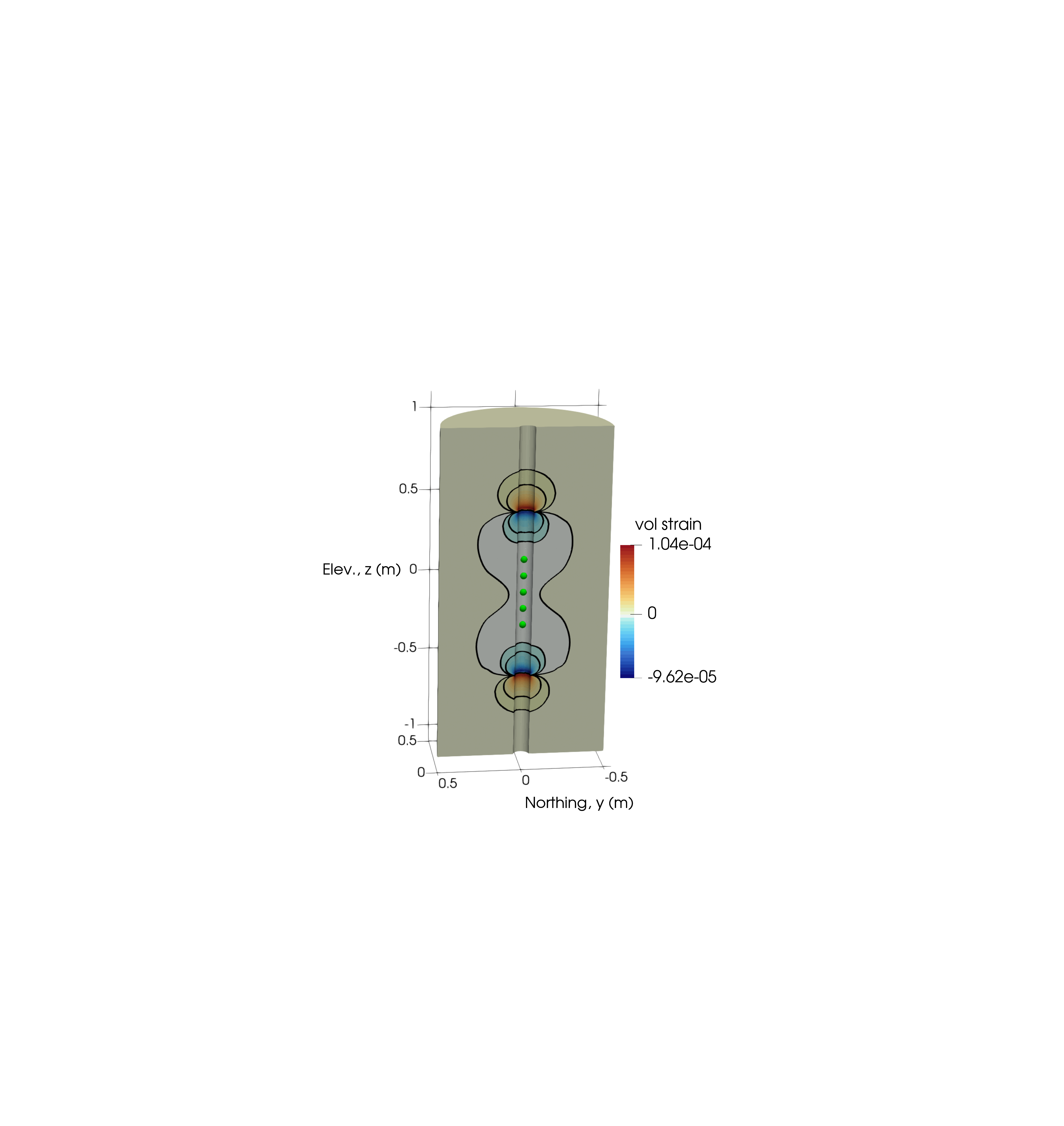}{$\varepsilon_{v}$ at time = $500$ s}[0.02][0.98][yshift=-3.5mm]
    \caption{}
    \label{fig:vstrain_500s}
  \end{subfigure}\hfill
  \begin{subfigure}[t]{0.33\textwidth}
    \OverlayGraphicLabel[
  scale=0.13,trim={28cm 27cm 28cm 27cm},clip
]{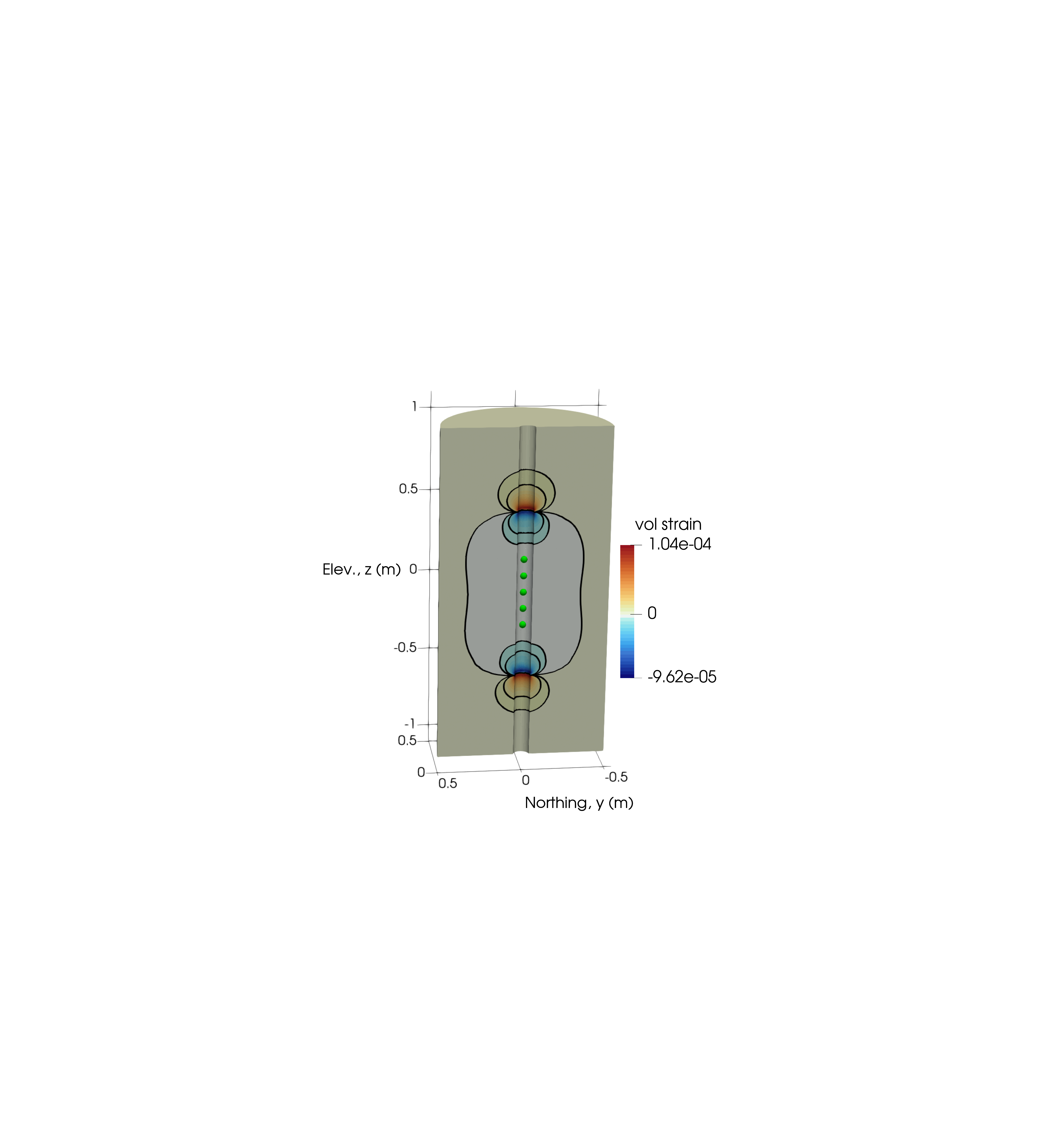}{$\varepsilon_{v}$ at time  = $10^5$ s}[0.02][0.98][yshift=-3.5mm]
    \caption{}
    \label{fig:vstrain_1.e5s}
  \end{subfigure}\hfill
  \caption{Mechanical response in the vicinity of the cylindrical packer for a cropped section of the model. The stress snapshots represent the end of pressure ramp phase ($p_p=20$ MPa, $t=10$ s): (a) hoop stress $\sigma_{\theta \theta}$, (b) radial stress $\sigma_{rr}$, and (c) axial stress $\sigma_{zz}$. Panels (d)–(f) show the evolution of volumetric strain, with compression localized along the axis of the applied traction and extensional strain developing above and below the packer.}
  \label{fig:3d_mech}
\end{figure}

At the end of the pressure ramp up ($t=10$ seconds), stress perturbations are concentrated in the rock surrounding the packer interval (Fig.~\ref{fig:3d_mech}). The radial stress, $\sigma_{rr}$, is most compressive at the cavity wall and approaches its far-field value with increasing radial distance, consistent with the traction applied normal to the wall (Fig.~\ref{fig:stress_rr_10s}). The hoop stress, $\sigma_{\theta\theta}$, differs most from its far-field value in the rock adjacent to the packer wall (Fig.~\ref{fig:stress_tt_10s}). This pattern is consistent with stress distributions around pressurized cylindrical cavities and poroelastic boreholes \citep{DetournayCheng1988,ThomasWeijermars2018}. The axial stress, $\sigma_{zz}$, varies sharply near the packer ends, where the boundary and loading conditions change (Fig.~\ref{fig:stress_zz_10s}). These gradients mark the three-dimensional end effects of the finite packer interval.

The effective stress briefly becomes less compressive just after $t=10$ seconds (Fig.~\ref{fig:obs_pressure_stress}). The rebound coincides with the end of the linear ramp, when the loading rate drops to zero. This rebound is a numerical artifact of the loading discontinuity, which could be reduced by smoothing the pressure ramp near 10 seconds (i.e., enforcing a continuous time derivative of the applied load).

The volumetric strain evolution (Fig.~\ref{fig:vstrain_10s}-~\ref{fig:vstrain_1.e5s}) captures the overall mechanical response near the packer: compression localized along the axis of the applied traction and extensional strain developing above and below the packer.

% paraview state:
% results from hme_borehole_20mpa_rtol_10cm_obs-geomech-0*.xmf
\subsection{Electrical response}
\begin{figure}
  \centering
    \centering
  \begin{subfigure}[t]{0.5\textwidth}
    \centering
    \includegraphics[scale=0.8, trim={1.25cm 0.5cm 1cm 0cm},clip]{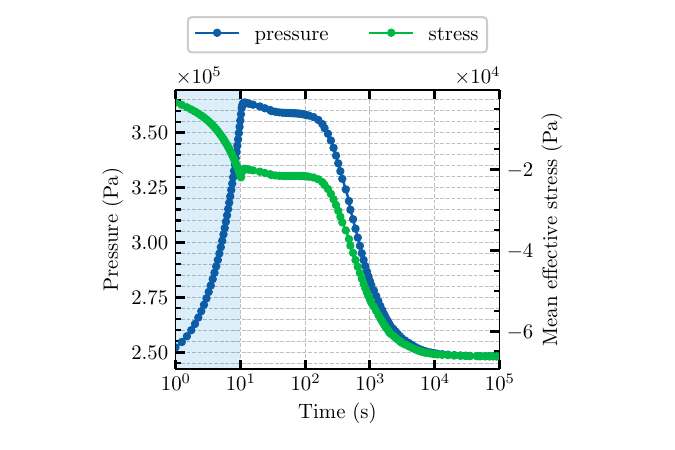}
    \caption{}
    \label{fig:obs_pressure_stress}
  \end{subfigure}\hfill
  \begin{subfigure}[t]{0.5\textwidth}
    \centering
    \includegraphics[scale=0.8, trim={1.25cm 0.5cm 1cm 0cm},clip]{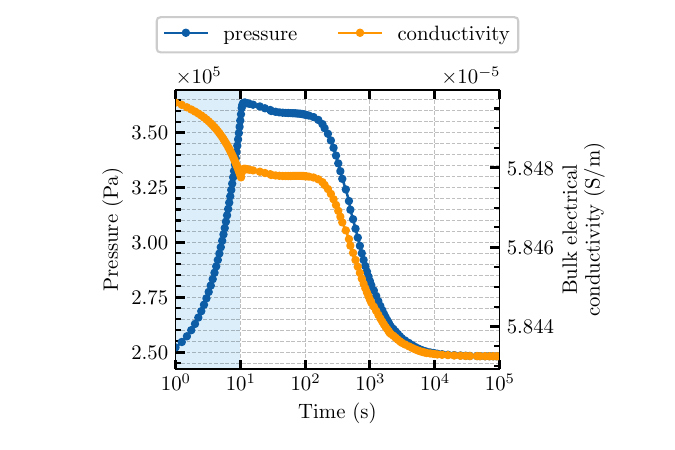}
    \caption{}
    \label{fig:obs_pressure_bec}
  \end{subfigure}
  \caption{Temporal evolution of pore pressure, mean effective stress, and bulk electrical conductivity over the simulation between $10^0$ - $10^5$ seconds. Under the tension-positive sign convention, more negative mean effective stress values indicate greater compression. The observation point represents the measurements at a reference point $10$ cm ($0.1L$) away from the packer at $z = 0$ m. The shaded region spanning $10^0$ - $10^1$ seconds marks the pressure ramp-up phase.}
  \label{fig:temporal_plot}
\end{figure}

\paragraph{Bulk electrical conductivity.}
During loading ($t < 10$ seconds), the load applied by the packer causes negative volumetric strain, which reduces the pore space and decreases electrical conductivity (Fig.~\ref{fig:obs_pressure_bec}). After the packer pressure is held constant, pore pressure dissipates and effective stress continues to increase, leading to further pore-space closure and a continued reduction in bulk conductivity. Overall, the observed conductivity decrease is consistent with increasing effective stress.

% -----------------------------
% plots generated using: 
%examples/borehole_3d_1vol/plot_obs26_pressure_stress_conductivity.py

% results are from this basecase: %hme_borehole_ramp_fullrun_fixSlope_withInitCond.in

% on deception:
% /rcfs/projects/dvztj/alku082/borehole_3d_1vol
% -----------------------------

\begin{figure}
  \begin{subfigure}[t]{0.5\textwidth}
    \centering
    \includegraphics[scale=0.78, trim={1.25cm 0.5cm 1cm 0cm},clip]{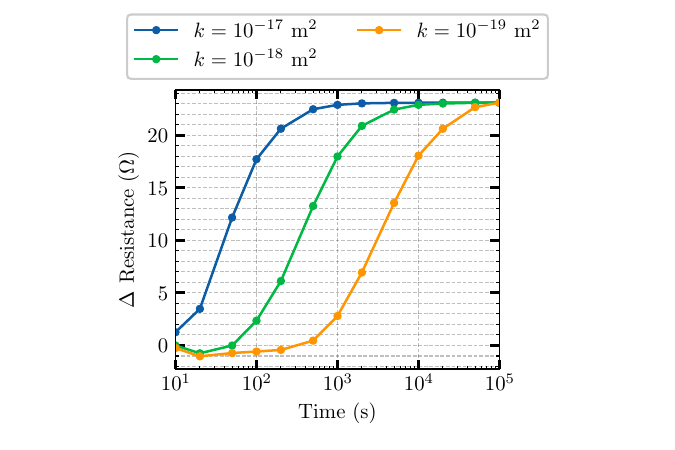}
    \caption{}
    \label{fig:resistivity}
  \end{subfigure}\hfill
    \begin{subfigure}[t]{0.5\textwidth}
    \centering
    \includegraphics[scale=0.78, trim={1.25cm 0.4cm 1cm 0.2cm},clip]{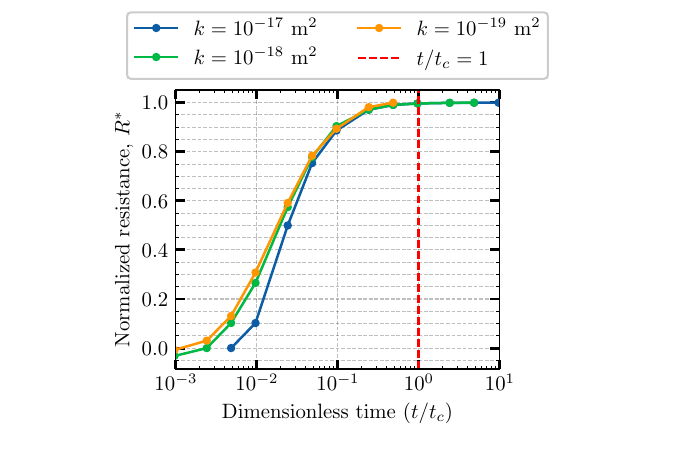}
    \caption{}
    \label{fig:resistivity_dimless}
  \end{subfigure}
  \caption{Simulated electrical resistance signatures for selected host-rock permeabilities ($k$) spanning one order of magnitude above and below the base value ($k = 10^{-18}\,\mathrm{m}^2$).  The simulations in this figure use the stress--conductivity slope and electrical properties derived from measurements on Westerly granite. The resistance is computed using a Wenner-like electrode array. Current is injected between electrodes A and B, while the potential difference is measured between electrodes M and N. All permeability cases exhibit an S-shaped resistance transient. (b) Dimensionless resistance plot with $R^*=(R-R_{10})/(R_\infty-R_{10})$, where $R_{10}$ is the resistance at $t=10$ seconds and $R_\infty$ is the late-time value. The dimensionless time is $t/t_c$, where $t_c$ is the characteristic time (see Appendix \ref{app:fixed_stress_storage} for details).  
  }
  \label{fig:vary_perm}
\end{figure}

\paragraph{In-situ permeability.}
Rock permeability controls how rapidly the pressure perturbation generated by packer inflation decays and how quickly effective stress and bulk conductivity evolve (Fig.~\ref{fig:vary_perm}). For fixed fluid viscosity, storage, and characteristic length,
Eq.~\eqref{eq:app_pressure_diffusion_timescale} shows that the
pressure-diffusion (relaxation) time scale is inversely proportional to
permeability ($t_c\propto k^{-1}$). As permeability increases,
the resistance approaches its new drained equilibrium more rapidly.

Similar late-time resistance values are consistent with a common drained equilibrium under sustained packer load. As excess pore pressure dissipates, the flow field approaches its initial hydrostatic distribution in all cases. The equilibrium porosity and effective stress are then determined by sustained load, poroelastic properties, and boundary conditions. Permeability governs how quickly this state is reached.

% results using: plot_meas1_resistance_rocks.py
% input files: 
% hme_borehole_ramp_fullrun_fixSlope_withInitCond.in
%
% on deception:
% /rcfs/projects/dvztj/alku082/borehole_3d_1vol

\begin{figure}
    \centering
    \includegraphics[scale=0.78, trim={0cm 0cm 0cm 0cm},clip]{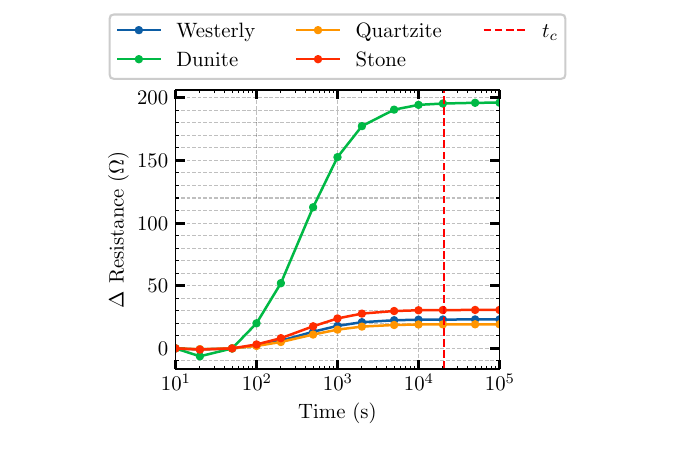}
  \caption{Simulated transfer-resistance signatures for different conductivity--stress relations (or lithologies). All cases share the same hydro--mechanical evolution for a fixed permeability ($k = 10^{-18} \,\ m^2$); differences in the magnitude of transfer resistance reflect only the assumed conductivity--stress relation. Slope values are listed in Table~\ref{tab:model_setup}.}
  \label{fig:vary_slope}
\end{figure}

\paragraph{Bulk electrical conductivity and stress sensitivity.}
By contrast, varying the conductivity--stress relation in
Eq.~\eqref{eq:brace_increment}---the conductivity--stress slope
$s$ and the baseline bulk electrical conductivity $\sigma_{e,0}$---changes
how a given effective-stress history translates into a transfer-resistance
response. We use values derived from measurements on Westerly granite,
Stone Mountain granite, quartzite, and dunite (Table~\ref{tab:model_setup}).
Because permeability and poroelastic properties are kept fixed, all
cases share the same pore-pressure, deformation, and effective-stress
histories. The baseline conductivity sets the initial value, while the
slope determines the absolute change in conductivity per unit increase
in mean effective compression. Dividing the conductivity change by
the baseline value from Eq.~\eqref{eq:brace_increment} gives the fractional change
\begin{equation}
\frac{\sigma_e-\sigma_{e,0}}{\sigma_{e,0}}
=
\frac{s}{\sigma_{e,0}}
\left(\sigma'_{v,0}-\sigma'_v\right).
\label{eq:fractional_conductivity_change}
\end{equation}
The ratio $s/\sigma_{e,0}$ gives the fractional change in conductivity
per unit increase in mean effective compression. For comparable
fractional changes in conductivity, a lower baseline conductivity can
yield a larger absolute change in transfer resistance. This helps
explain why dunite, which has the lowest baseline conductivity and
the smallest slope magnitude of the four cases, produces the largest
transfer-resistance change in Fig.~\ref{fig:vary_slope}.

\section{Discussion}\label{sec:discussion}

A key consideration in interpreting the simulated borehole response is how mechanical deformation is mapped to electrical conductivity. In this study, the bulk conductivity is updated directly from a laboratory-based relationship parameterized in terms of mean effective stress. An alternative approach is to relate changes in poroelastic porosity to electrical conductivity through petrophysical mixing laws such as Archie's law \citep{Archie1942} or the Waxman--Smits model \citep{waxman_1968}. We chose the empirical stress--conductivity formulation because applying Archie- or Waxman--Smits-type relations in low-porosity crystalline rocks introduces substantial uncertainty in petrophysical parameters (e.g., cementation exponent and surface conductivity) and does not readily capture how tiny reductions in bulk porosity from microcrack closure alter pore-network connectivity. Nevertheless, both our mean-effective-stress formulation and standard porosity-based relations share a mechanical limitation in a cylindrical borehole geometry: radial packer inflation generates large compressive radial stresses and tensile hoop stresses that are opposite in sign and largely cancel in the mean stress and volumetric strain. Consequently, whether conductivity is driven by the mean effective stress or by the recovery of volumetric porosity, an isotropic formulation captures only the residual volumetric component of the loading and does not account for shear and directional normal stresses that can further reduce the pore space and electrical conductivity around the borehole.

Despite this conservative, isotropic representation of the stress--conductivity coupling, the simulated reduction in near-borehole electrical conductivity is consistent with field observations. Using time-lapse ERT, \citet{Johnson_2024} imaged decreases in bulk electrical conductivity around pressurized, packer-isolated borehole intervals in saturated crystalline rock and proposed that tracking the evolution of this conductivity anomaly at sufficient temporal resolution could help estimate near-borehole permeability. The proposed surface-mounted electrodes would monitor this evolution through changes in transfer resistance measured at the borehole wall while packer pressure is held constant. The simulations predict transfer-resistance changes, $\Delta R$, of tens to hundreds of ohms during the pressure hold. The electrical forward model uses a reference current of $1\,\mathrm{A}$, and the computed voltage differences are divided by this current to obtain transfer resistance. At an achievable field injection current $I_{\mathrm{field}}$, the corresponding voltage change would be $\Delta V_{\mathrm{field}} = I_{\mathrm{field}}\Delta R$. Following the repeated baseline survey approach of \citet{Johnson_2024}, repeated voltage measurements under stable baseline conditions could be used to estimate the standard deviation of voltage changes, $\sigma_{\Delta V}$, over intervals comparable to the poroelastic relaxation time. The expected field signal-to-noise ratio could then be estimated as $\lvert I_{\mathrm{field}}\Delta R\rvert/\sigma_{\Delta V}$.

The simulated permeability sensitivity in Fig.~\ref{fig:vary_perm} shows
that the transfer resistance approaches its late-time value more
rapidly as the permeability increases. This trend is consistent with
the inverse dependence of the hydraulic diffusion time on
permeability in Eq.~\eqref{eq:app_pressure_diffusion_timescale}.
The proposed approach is analogous to hydraulic pulse-decay
tests, which infer permeability from the rate of pressure relaxation
\citep{BraceWalshFrangos_1968}. Here, we build on the proposal by
\citet{Johnson_2024} to use the transient electrical response to packer
loading to constrain near-borehole permeability. A practical metric
is the relaxation half-time $\tau_{50}$, defined as the time elapsed
from the end of the loading ramp until the normalized resistance change
reaches $R^*=0.5$. We propose comparing the observed
transfer-resistance half-time with that of a reference simulation
using the same packer geometry, loading history, and electrode
placement. Provided that the hold period is long enough to resolve
the late-time resistance and $\tau_{50}$ scales approximately as $1/k$
over the permeability range of interest, the effective
near-borehole permeability can be estimated as
\begin{equation}
k_{\mathrm{est}}
\approx
k_{\mathrm{ref}}
\frac{\tau_{50,\mathrm{ref}}}{\tau_{50,\mathrm{obs}}},
\label{eq:permeability_estimate}
\end{equation}
where $k_{\mathrm{ref}}$ is the permeability used in the reference
simulation, and $\tau_{50,\mathrm{ref}}$ and $\tau_{50,\mathrm{obs}}$
are the reference and observed relaxation half-times, respectively.

Because both permeability and poroelastic storage influence the
relaxation time, independent constraints on storage can reduce
uncertainty in the permeability estimate. Storage can be estimated
from laboratory measurements of poroelastic properties on
representative water-saturated core samples
\citep[e.g.,][]{GhassemiZhou2022UtahFORGE}. Electrode spacing
influences which parts of the evolving conductivity field are sampled most strongly by the transfer-resistance measurement.

Beyond signal detectability and constitutive parameterization, interpreting field measurements requires considering geologic complexities not represented in our idealized model. Because the present framework serves as a proof of concept, it assumes a homogeneous, isotropic poroelastic medium to isolate the fundamental coupling among packer-induced stress, porosity reduction, and electrical conductivity. In reality, low-porosity, low-permeability rocks are often strongly heterogeneous, exhibiting fractures and stress-induced anisotropy \citep{Zoback_2007, ZimmermanBodvarsson1996, GustafsonS_2000}. These features introduce localized and directional deformation that can imprint spatially diagnostic signatures onto the electrode array measurements. Incorporating such heterogeneity and anisotropy into the modeling framework is a natural extension of this work and would broaden the diagnostic information recoverable from time-lapse transfer-resistance measurements.

\section{Conclusion}\label{sec:conclusion}
We developed a three-dimensional multiphysics modeling framework in PFLOTRAN to evaluate whether an inflatable borehole packer equipped with surface-mounted electrodes can be used to characterize very low-permeability rock in situ. The model couples fluid flow and poroelastic deformation, linking the mechanical response to electrical conduction through a laboratory-based conductivity--stress relationship. Simulated pore pressure, bulk electrical conductivity, and transfer resistance show good agreement with analytical solutions for the one-dimensional Terzaghi consolidation benchmark.

In the field-scale borehole simulations, packer inflation produces an initial pore-pressure increase followed by gradual dissipation; as excess pore pressure dissipates, effective stress increases, porosity decreases, and bulk electrical conductivity drops, resulting in a simulated rise in transfer resistance. While the amplitude of this transfer-resistance response is governed by the poroelastic properties and the conductivity--stress relationship, its characteristic timescale is controlled by formation permeability for a given fluid viscosity, storage, and drainage geometry.

This sensitivity of the transfer-resistance transient to permeability suggests that time-lapse electrical monitoring during packer loading could complement conventional hydraulic tests in tight formations where flow rates are too small to measure reliably. Quantitatively interpreting the electrical transient in terms of permeability, however, requires constraints on formation storage and drainage conditions. Future field experiments are needed to establish the repeatability of the electrical signal during packer inflation and to determine the range of near-borehole permeabilities that can be resolved in practice.

\subsubsection*{Acknowledgements}
This research was supported by CUSSP (Center for Understanding Subsurface Signals and Permeability), funded by the U.S. Department of Energy (DOE), Office of Science under FWP 81834. PNNL is operated for the DOE by Battelle Memorial Institute under contract DE-AC05-76RL01830. This paper describes objective technical results and analysis. Any subjective views or opinions that might be expressed in the paper do not necessarily represent the views of the U.S. Department of Energy or the United States Government.

\subsubsection*{Data and code availability}

The open-source PFLOTRAN code is available on Bitbucket at
\url{https://bitbucket.org/pflotran/pflotran/}. The corresponding
author will upload all simulation input files and post-processing
scripts needed to reproduce the results reported in this manuscript
to Zenodo. Until the files are publicly available on Zenodo, they
are available upon request from the corresponding author.

\begin{appendices}
\section*{Appendices}

\section{Verification of flow--mechanics--electrical coupled problem}
\label{app:terzaghi_verification}

We consider a laterally constrained, isotropic poroelastic column of
length $L$ subjected to a step increase in axial
compressive stress $q$. Terzaghi's
consolidation solution gives the excess pore pressure $p(x,t)$
\citep{Terzaghi_1943} as
\begin{equation}
  p(x,t)
  = \frac{4p_0}{\pi}
    \sum_{m=0}^{\infty}
    \frac{1}{2m+1}
    \sin\!\left(\frac{(2m+1)\pi x}{2L}\right)
    \exp\!\left(-\frac{(2m+1)^2\pi^2 c_v t}{4L^2}\right),
  \qquad t>0.
  \label{eq:terzaghi_pressure}
\end{equation}
Here $p_0$ is 
\begin{equation}
  p_0=\frac{bMq}{H+b^2M},
  \label{eq:terzaghi_initial_pressure}
\end{equation}
where $H=\lambda+2G$ is the drained constrained modulus. The coefficient of consolidation $c_v$ is
\begin{equation}
  c_v
  = \frac{k}{\mu_f}
    \left(\frac{1}{M}+\frac{b^2}{H}\right)^{-1}.
  \label{eq:terzaghi_pressure_diffusion}
\end{equation}
Biot's effective-stress relation and the plane strain conditions give the axial and lateral effective-stress increments,
\begin{align}
  \Delta\sigma'_{xx}(x,t) &= -q + b\,p(x,t),
  \label{eq:terzaghi_axial_stress}\\
  \Delta\sigma'_{yy}(x,t) = \Delta\sigma'_{zz}(x,t)
    &= \frac{\nu}{1-\nu}\,\Delta\sigma'_{xx}(x,t),
  \label{eq:terzaghi_lateral_stress}
\end{align}
where $\nu$ is Poisson's ratio.
The mean effective-stress increment is therefore
\begin{equation}
  \Delta\sigma'_v(x,t)
  = \frac{\Delta\sigma'_{xx}+\Delta\sigma'_{yy}
                 +\Delta\sigma'_{zz}}{3}
  = \frac{1+\nu}{3(1-\nu)}\left[-q+b\,p(x,t)\right].
  \label{eq:terzaghi_mean_stress}
\end{equation}
Using $\sigma'_{v,0}-\sigma'_v=-\Delta\sigma'_v$ in
Eq.~\eqref{eq:brace_increment} gives
\begin{equation}
  \sigma_e(x,t)
  = \sigma_{e,0}(x)
  + s\,\frac{1+\nu}{3(1-\nu)}\left[q-b\,p(x,t)\right],
  \label{eq:terzaghi_conductivity}
\end{equation}
where $\sigma_{e,0}(x)$ is the conductivity in the unloaded state
and $s$ is the conductivity slope with respect to increasing
mean effective compression. Applying the hydrostatically
calibrated slope to this column assumes that the stress dependence
of conductivity is governed by the mean effective stress.

For one-dimensional conduction, an axial current $I$ produces a uniform current density $I/A$, where $A$ is the cross-sectional area. Integrating Ohm's law between the potential electrodes $M$ and $N$, located at $x_M$ and $x_N$, respectively, gives the analytical transfer resistance,

\begin{equation}
  R_{MN}(t)
  = \frac{1}{A}
    \int_{x_M}^{x_N}\frac{\mathrm{d}x}{\sigma_e(x,t)}.
  \label{eq:terzaghi_resistance}
\end{equation}
For $I=1\,\mathrm{A}$, the voltage difference in volts gives the
numerical value of $R_{MN}$ in ohms.

\begin{table}
\centering
\caption{Model parameters used in the verification of flow--mechanics--electrical coupled problem.}
\label{tab:terzaghi_ert_params}
\setlength{\tabcolsep}{25pt}
\begin{tabular}{lll}
\hline
Parameter & Value & Unit \\
\hline
\multicolumn{3}{l}{\textit{Geometry}}\\
Domain length, $L_x$ & 1 & m \\
Domain width, $L_y$ & 0.1 & m \\
Domain height, $L_z$ & 0.1 & m \\
\hline
\multicolumn{3}{l}{\textit{Flow model}}\\
Permeability, $k$ & 1.e-8 & m$^2$ \\
Porosity, $\phi$ & 0.2 & -- \\
Fluid viscosity, $\mu$ & 1 & Pa$\cdot$s \\
Fluid bulk modulus, $K_f$ & $\infty$ & Pa \\
\hline
\multicolumn{3}{l}{\textit{Mechanical model}}\\
Young's modulus, $E$ & 100 & MPa \\
Poisson's ratio, $\nu$ & 0.2 & -- \\
Biot coefficient, $b$ & 1 & -- \\
Applied compressive stress, $w$ & 1 & MPa \\
\hline
\multicolumn{3}{l}{\textit{ERT model}}\\
Baseline electrical conductivity, $\sigma_{b0}$ & 5.85e-5 & S/m \\
Brace stress conductivity slope & $-1.0206$e-6 & (S/m)/MPa \\
Number of electrodes, $N_e$ & 5 & -- \\
Distance between potential electrodes & 10.42 & cm \\
\hline
\multicolumn{3}{l}{\textit{Mesh and domain discretization}}\\
Number of tetrahedral elements, $N_{ele}$ & $\approx10.2$k & elements \\
Number of Voronoi cells, $N_{cv}$ & $\approx2.4$k & cells \\
Flow degrees of freedom, $N_{flow}$ & $\approx2.4$k & -- \\
Mechanical degrees of freedom, $N_{mech}$ & $\approx7.1$k & -- \\
Electrical degrees of freedom, $N_{ert}$ & $\approx2.4$k & -- \\
\hline
\end{tabular}
\end{table}

\section{Poroelastic storage and time scale for pressure-diffusion}
\label{app:fixed_stress_storage}
To derive the storage term used in our flow-mechanics coupled solution approach, we let $\Delta p=p-p^0$ and $\Delta\boldsymbol{\sigma}=\boldsymbol{\sigma}-\boldsymbol{\sigma}^0$ denote changes or perturbation of pressure and stress, respectively, from the initialized reference state. Then the change in fluid mass per unit reference bulk volume, normalized by the initial fluid density, is
\begin{equation}
\zeta=\frac{\rho_f\phi-\rho_f^0\phi^0}{\rho_f^0}.
\end{equation}
Linearizing about the initialized state and using the Lagrangian
porosity relation (Eq.~\eqref{eq:lagrangian_porosity_increment} and Eq.~\eqref{eq:linearized_fluid_storage}) gives
\begin{equation}
\delta\zeta
=\delta\phi+\phi^0c_f\,\delta p
=b\,\delta\varepsilon_v+\frac{1}{M}\delta p,
=b\,\delta\varepsilon_v+S_\varepsilon\,\delta p.
\label{eq:delta_zeta}
\end{equation}
Here $S_\varepsilon$ is the storage
coefficient at fixed strain. The increment in the mean total stress (Eq.~\eqref{eq:stress_strain}) follows
\begin{equation}
\delta\sigma_v
=K_{\mathrm{dr}}\,\delta\varepsilon_v-b\,\delta p,
\qquad
\sigma_v=\frac{1}{3}\operatorname{tr}(\boldsymbol{\sigma}),
\qquad
K_{\mathrm{dr}}=\lambda+\frac{2G}{3}.
\label{eq:app_mean_stress_increment}
\end{equation}

In the flow step, the fixed-stress split approach holds the mean total stress constant ($\delta\sigma_v=0$). The strain increment associated with
the pressure change,
\begin{equation}
\left.\delta\varepsilon_v\right|_{\delta\sigma_v=0}
=\frac{b}{K_{\mathrm{dr}}}\,\delta p.
\label{eq:app_fixed_stress_predictor}
\end{equation}

Substituting this increment into the fluid-content relation, Eq.~\eqref{eq:delta_zeta}, gives the poroelastic storage term for the fixed-stress split approach,
\begin{equation}
\delta\zeta=S_{\text{fixed stress}}\,\delta p,
\quad
S_{\text{fixed stress}}=\frac{1}{M}+\frac{b^2}{K_{\mathrm{dr}}}.
\label{eq:app_fixed_stress_storage}
\end{equation}

We are interested in a source-free pressure perturbation about a hydrostatic
reference state in a homogeneous medium. To derive the pressure-diffusion (relaxation) time scale, the fluid density is evaluated at its reference value in the Darcy mass flux and gravity term while retaining the contribution of fluid compressibility to the linearized storage term. Under these assumptions, the linearized mass balance and Darcy's law give
\begin{equation}
\frac{\partial \Delta p}{\partial t}
= D_{\text{fixed stress}}\,\nabla^2\Delta p,
\qquad
D_{\text{fixed stress}}
= \frac{k}{\mu_f}\frac{1}{S_{\text{fixed stress}}}.
\label{eq:app_fixed_stress_diffusivity}
\end{equation}
Here $D_{\text{fixed stress}}$ is the hydraulic diffusivity for the fixed-stress
flow step. For a characteristic hydraulic length $L$,
the time scale for a pressure perturbation to diffuse over a distance
of order $L$ is
\begin{equation}
t_c
= \frac{L^2}{D_{\text{fixed stress}}}
= \frac{\mu_f}{k} S_{\text{fixed stress}} L^2.
\label{eq:app_pressure_diffusion_timescale}
\end{equation}

\end{appendices}
\begin{comment}
\subsubsection*{Declaration of generative AI use}

The lead author used ChatGPT (OpenAI) to assist with an early draft of
the Discussion and to check the mathematical derivations in the appendices.
Grok (xAI) and Gemini (via Google Antigravity) were used to help
write Python scripts for plotting simulation results and formatting
ParaView figures. The lead author independently verified all
AI-generated material used in preparing the manuscript. The authors
take full responsibility for the content of the published article.
\end{comment}
%\nolinenumbers
\bibliography{references}

\end{document}